\documentclass[twocolumn,trackchanges]{aastex701}

\newcommand{\sfont}[1]{{\scriptscriptstyle\rm #1}}

\newcommand*{\Euclid}{\textit{Euclid}}
\newcommand{\IE}{\ensuremath{I_\sfont{E}}}
\newcommand{\YE}{\ensuremath{Y_\sfont{E}}}
\newcommand{\JE}{\ensuremath{J_\sfont{E}}}
\newcommand{\HE}{\ensuremath{H_\sfont{E}}}
\newcommand{\microns}{$\mathrm{\mu m}$}

\usepackage{graphicx}

\usepackage{booktabs}
\usepackage{multirow}
\usepackage{makecell}
\usepackage{ragged2e}
\usepackage{changepage}
\usepackage{subcaption}
\usepackage{tablefootnote}
\usepackage{amsmath} 
\usepackage{hyperref}
\hypersetup{colorlinks=true}

\begin{document}

\title{First Field Brown Dwarf Binary Discovered with Euclid: Euclid\;J1807+66AB, \\a Wide L/T Transition Binary}

\author[orcid=0000-0003-4269-4779,sname='Sara Muñoz Torres']{S. Muñoz Torres}
\affiliation{Instituto de Astrofísica de Canarias, La Laguna, Spain} 
\affiliation{Universidad de La Laguna, Dpto. de Astrofísica, La Laguna, Spain}
\email[show]{sara.munoz@iac.es}  

\author[gname='Carlos Dominguez Tagle']{C. Dominguez-Tagle}
\affiliation{Instituto de Astrofísica de Canarias, La Laguna, Spain} 
\affiliation{Universidad de La Laguna, Dpto. de Astrofísica, La Laguna, Spain}
\email{carlos.dominguez@iac.es}

\author[orcid=0000-0002-1208-4833, gname='Eduardo Martín']{E. L. Martín}
\affiliation{Instituto de Astrofísica de Canarias, La Laguna, Spain} 
\affiliation{Universidad de La Laguna, Dpto. de Astrofísica, La Laguna, Spain}
\email{ege@iac.es}

\author[gname='Victor Sanchez Béjar']{V. J. S. Béjar}
\affiliation{Instituto de Astrofísica de Canarias, La Laguna, Spain} 
\affiliation{Universidad de La Laguna, Dpto. de Astrofísica, La Laguna, Spain}
\email{victor.bejar@iac.es}

\author[gname='Marusa Zerjal']{M. \v{Z}erjal}
\affiliation{Instituto de Astrofísica de Canarias, La Laguna, Spain} 
\affiliation{Universidad de La Laguna, Dpto. de Astrofísica, La Laguna, Spain}
\email{mzerjal@iac.es}

\author[gname='Nicolas Lodieu']{N. Lodieu}
\affiliation{Instituto de Astrofísica de Canarias, La Laguna, Spain} 
\affiliation{Universidad de La Laguna, Dpto. de Astrofísica, La Laguna, Spain}
\email{nlodieu@iac.es}

\author[gname='Nikola Vitas']{N. Vitas}
\affiliation{Instituto de Astrofísica de Canarias, La Laguna, Spain} 
\affiliation{Universidad de La Laguna, Dpto. de Astrofísica, La Laguna, Spain}
\email{nikola.vitas@iac.es}

\author[gname='Nafise Sedigui']{N. Sedighi}
\affiliation{Instituto de Astrofísica de Canarias, La Laguna, Spain} 
\affiliation{Universidad de La Laguna, Dpto. de Astrofísica, La Laguna, Spain}
\email{nafise.sedighi@iac.es}

\author[orcid=0000-0002-5378-2240,gname='S. Tsilia']{S. Tsilia}
\affiliation{Instituto de Astrofísica de Canarias, La Laguna, Spain} 
\affiliation{Universidad de La Laguna, Dpto. de Astrofísica, La Laguna, Spain}
\email{stella@iac.es}

\author[gname='Khalid Barkaoui']{K. Barkaoui}
\affiliation{Instituto de Astrofísica de Canarias, La Laguna, Spain} 
\affiliation{Astrobiology Research Unit, Université de Liège, Allée du 6 Août 19C, B-4000 Liège, Belgium}
\affiliation{Department of Earth, Atmospheric and Planetary Sciences, Massachusetts Institute of Technology, Cambridge, MA 02139, USA}
\email{khalid.barkaoui@iac.es}

\author[0000-0001-5392-2701]{Jerry J.-Y.\ Zhang}
\affiliation{Department of Physics and Astronomy, The University of Western Ontario, 1151 Richmond St, London, ON N6A 3K7, Canada}
\affiliation{Institute for Earth and Space Exploration, The University of Western Ontario, 1151 Richmond St, London, ON N6A 3K7, Canada}
\email{junyan.zhang@uwo.ca}


\begin{abstract}
Wide, resolved brown dwarf binaries are exceptionally rare in the field, as the vast majority of substellar binaries are tightly bound. We present the identification and characterization of Euclid DR1 J180744.182+664252.80 and Euclid DR1 J180744.191+664253.34 (hereafter Euclid\;J1807+66AB for the pair), a wide ultracool binary resolved in \Euclid\ Quick Data Release 1 (Q1) and Data Release 1 (DR1) images of the \Euclid\ Deep Fields. Using \Euclid\ slitless spectra and follow--up spectroscopy from the Gran Telescopio Canarias (GTC), we classify the system by matching the blended spectra to synthetic binary templates built from the SpeX Prism Library standards, which yields spectral types of L6$_{-2}^{+1}$ and T3$_{-5}^{+1}$ for the primary and secondary, respectively. The \Euclid\ astrometry gives a parallax of $8.4\pm2.0$~mas, corresponding to a distance of $119 \pm 28$~pc, and an angular separation of $0\farcs527\pm0\farcs002$, equivalent to a projected separation of $63\pm15$~AU. Physical parameters derived with evolutionary models yield masses of $0.062^{+0.008}_{-0.015}\,M_\odot$ and $0.059^{+0.010}_{-0.015}\,M_\odot$  and a common age of $1.9^{+2.0}_{-1.0}$~Gyr, consistent with a coeval pair. Euclid\;J1807+66AB is one of the very few wide binaries found in the field and the most distant identified to date. Its detection demonstrates the power of \Euclid's spatial resolution to uncover binary systems that provide key constraints on substellar formation and evolution scenarios.

\end{abstract}


\section{introduction} 

Following the discovery of the first brown dwarfs (BDs), Teide 1  \citep{rebolo1995} and Gliese\,229B  \citep{nakajima1995}, binary systems consisting of pairs of BDs have been identified, the first of which were DENIS-P\,J1228.2-1547 \citep{Martin1999Sci...283.1718M} and PPL 15 \citep{Basri1999AJ....118.2460B}, which was initially identified as a single BD. This is also the case with Gliese\,229B, which has recently been revealed to be a binary system comprising two BDs, Gliese\,229BaBb \citep{xuan2024}. The binary fraction determined through surveys targeting old field BDs is typically found to range between 5$\%$ and 20$\%$ \citep{Martin2000, Close_2003,  Bouy2003AJ....126.1526B, Gizis2003Hubble, Burgasser_2006_2, Fontanive2018, Fontanive2023_10.1093/mnras/stad2870}. This reflects a direct continuation of the multiplicity trends observed in the stellar regime, wherein the overall binary frequency systematically decreases as a function of later primary spectral types and lower masses \citep{Fontanive2018, Fontanive2023_10.1093/mnras/stad2870}. As surveys extend towards the coolest spectral classes, the binary fraction of field BDs continues to decrease, along with their physical separation. BD binaries are usually found on tightly bound orbits, with a peak separation of around $\sim$ 4 AU, and are highly concentrated near equal-mass systems, with over 77$\%$ of systems exhibiting mass ratios greater than 0.8 \citep{Martin2003ApJ...594..525M,Bouy2003AJ....126.1526B,Allen_2007, burgasser2007}. Moreover, the study of substellar multiplicity is of particular importance in constraining formation scenarios, including ejection (e.g., \citealp*{Reipurth_2001}; \citealp{Bate2002,Bate2009}), disk fragmentation (e.g., \citealp*{Goodwin2007}; \citealp{Li_2015}), and turbulent fragmentation (e.g., \citealp*{Padoan_2004}).

While the detection of wide systems, i.e., with separations greater than 20 AU \citep{burgasser2007}, has been reported in young systems (e.g., \citealp{Luhman_2004, Close_2007, Bejar_2008,Luhman_2009, Strampelli_2020, DeFurio_2022}), very few wide systems have been found at field age (e.g., 2MASS J1550+1455AB, a L3.5+L4 system separated by 30\,AU \citep{Burgasser_2009}, SIMP J1501--0135AB, a L4.5+L5.5 separated by 33\,AU \citep{Artigau_2011}, SDSS\,J1416+1348AB, a L6+late--T separated by 89\,AU \citep{Burningham2010,Scholz2010}; WISE 0226--021AB, a T8.5+Y0 system separated by  37\,AU \citep{Kirkpatrick_2019}, WISE 2150--7520AB, a L1+T8 separated by 341\,AU \citep{Faherty_2020}; CWISE J0146--0508AB, a L4+L8 separated by 129\,AU \citep{Softich_2022}, and CWISE J0617+1945AB, a L2+L4 separated by 37\,AU \citep{Humphreys_2023}). These wide systems may have formed in low density regions, as if they were formed in a cluster, it is likely that they would dissipate before entering the field ages \citep{Close_2007}.

In \cite{Dominguez-Tagle_2025}, a spectroscopic search of ultracool dwarfs (UCDs) was conducted, taking advantage of the European Space Agency’s \Euclid\ mission \citep{Euclid_overview}, where several spectra were classified as peculiar, owing to the differences with respect to the standard templates. A visual inspection of the \Euclid\ images revealed that one of these sources, classified as a L9 peculiar, corresponding to two objects in the catalog, Euclid DR1 J180744.182+664252.80 and Euclid DR1 J180744.191+664253.34, (hereafter Euclid J1807+66A, the primary, and Euclid J1807+66B, the secondary, respectively, and Euclid J1807+66AB for the pair), is, in fact, a binary system, fully resolved in the visible images, and barely resolved in the near-infrared images. This system was also classified as a T0 by \cite{Mohandasan2026}, and the secondary is listed in the photometric catalog by \cite{ZerjalQ1}. The primary is not included in that catalog as its ellipticity exceeds the established threshold of the selection criteria by approximately $0.009$.

In this work, we analyze and characterize the binary Euclid\;J1807+66AB, both spectroscopically and photometrically using the \Euclid\  Quick Release 1 (Q1) \citep{Q1-TP001} and the Data Release 1 (DR1) (Aussel et al. submitted; Tereno et al. submitted) data products. We include follow-up spectroscopic observations using the Gran Telescopio Canarias (GTC). This paper is organized as follows: In Section \ref{sec:data} we describe the data acquisition and reduction for the analysis of the object. In Section \ref{sec:euclid photometry}, we describe the deblending technique employed to separate the components in the \Euclid\ infrared images, and present the photometric results obtained from \Euclid\ data, along with the corresponding analysis and discussion of the magnitudes and colors. Subsequently, as this object is located in the \Euclid\ Deep Fields, we perform an astrometric analysis, including proper motion, parallax and distance results in Section \ref{sec:astrometric analysis}.  We introduce the spectral classification and analysis in Section \ref{sec:spectral analysis}.  In Section \ref{sec:physical properties}, we present the physical properties, such as $T_\mathrm{{eff}}$, mass and age, that have been derived for the primary and secondary components, using the theoretical evolutionary models. We discuss the object in Section \ref{sec: wide discussion} in the context of other wide binaries found in the literature. Finally, we present a summary of this work in Section \ref{sec:conclusions}.

\section{OBSERVATIONS AND DATA}
\label{sec:data}

\subsection{\Euclid\ Imaging and Slitless Spectroscopy}

 \Euclid\ space mission is equipped with two instruments. The VIS instrument operates with a broad optical filter centered at 0.67 \microns, and an effective width\footnote{Information available at the Spanish Virtual Observatory's website\ \url{http://svo2.cab.inta-csic.es/theory/fps/index.php?mode=browse&gname=Euclid&asttype=,.}} of 0.332\,\microns, defining the \IE\, magnitude \citep{EuclidSkyVIS}. The NISP instrument provides near-infrared imaging in three passbands, corresponding to the \YE, \JE, and \HE\, magnitudes, centered at 1.08\,\microns, 1.37\,\microns, and 1.77\,\microns, with effective widths of 0.233\,\microns, 0.355\,\microns, and 0.206\,\microns, respectively \citep{Schirmer-EP18}. The spatial resolution is $\sim$\,0.1\,arcsec/pixel, and  $\sim$\,0.3\,arcsec/pixel for VIS and NISP, respectively. The released NISP images are resampled to have the same pixel scale as the VIS ones. In its slitless spectroscopic mode, NISP uses low-resolution (R\,$\approx480$) grisms. The instrument operates across two distinct wavelength regimes: two red grisms covering the 1.206\,\microns\, to 1.892\,\microns\, range, and a blue grism that extends the spectral coverage from 0.926\,\microns\, to 1.366\,\microns\,  \citep{EuclidCol_Gillard}. The advantage of these spectroscopic observations, being space-based, is that they are free from the telluric absorption bands, which is crucial for the UCD analysis that exhibits water absorption.

For this study, we used the photometry from both the Q1 and DR1 in the \Euclid\ Deep Fields. The observations included in the Q1 consist of a single visit per field \citep{Q1-TP003}. In contrast, DR1 data include several epochs with individual visits of the same region. A total of eleven epochs are available for the object of study. Moreover, the Deep Field observations provide supplementary spectroscopic data using the blue grism, thereby extending the available wavelength coverage to lower wavelengths. For the photometric and spectroscopic analysis of DR1 data we use the stacked images and spectra. For the astrometric analysis we use the individual images available for the eleven epochs. 

\subsection{GTC Follow-up Spectroscopy}

To further characterize the system, extending the spectrum to include the optical and \textit{K}--band regions and obtaining a higher spectral resolution, dedicated  follow-up campaigns were conducted using the GTC at the Roque de los Muchachos Observatory, La Palma, as part of the observing program GTCMULTIPLE2D-25A (PI: E. L. Martín). The observations were carried out on different nights: near-infrared spectroscopy was acquired with the Espectrógrafo Multiobjeto Infra-Rojo (EMIR; \citealp{EMIR_Garzon_2022})  on 9 June 2025, while optical observations were subsequently performed using the Optical System for Imaging and low Resolution Integrated Spectroscopy (OSIRIS+) \citep{cepa2000osiris} on 20 June 2025. 

EMIR low-resolution spectra (R\,$\approx$\,600) were acquired using a 1\,arcsec slit for both the YJ and HK grisms, which cover the 0.85\,\microns\ to 1.35\,\microns, and 1.45\,\microns\ to 2.42\,\microns\ wavelength ranges, respectively. To perform an accurate subtraction of the high near-infrared sky background, the observations were executed following a standard ABBA nodding pattern along the slit with a 6\,arcsec offset. For the YJ grism observations, we used single integration times of 200\,s, completing multiple nodding cycles to reach a total exposure time of 2400\,s. Similarly, the HK observations consisted of 160\,s single integrations, resulting in a total accumulated exposure time of 2560\,s. The  OSIRIS+ observations were conducted using the R300R grating, which covers the wavelength range from 0.37\,\microns\ to 1.05\,\microns\ with  R\,$\approx$\,200  employing a 1\,arcsec slit. Two exposures of 1800\,s each were obtained, with an offset of 15\,arcsec between each exposure. The slit default orientation corresponds to the position angle to capture both components. Therefore, the extracted data represents the combined spectrum of the unresolved system.

To reduce EMIR observations, firstly, we used PyEMIR \citep{Pyemir} pipeline to obtain the sky-subtracted, rectified, and wavelength-calibrated 2D spectra, with the ABBA observation stacked. Subsequently, we obtained the 1D spectra using IRAF \citep{Tody1986}. The same procedure was followed to extract the 1D spectra of the telluric standard star, 55 Dra. The spectrum of the target was divided by the telluric spectrum, with the Paschen and Brackett lines previously masked, and multiplied by the spectrophotometric standard spectra from the ESO library\footnote{\url{https://www.eso.org/sci/observing/tools/standards/IR_spectral_library.html}} \citep{Pickles_1998}. OSIRIS+ observations were reduced using the PypeIt \citep{Prochaska2020} pipeline, which extracts the object spectra,  and performs the wavelength and flux calibrations. The standard star observed, Feige 66, was previously corrected for second-order contamination and was used to generate the sensitivity function for the instrumental response correction.

\begin{figure*}[t!]
    \centering
    \includegraphics[width=0.45\textwidth]{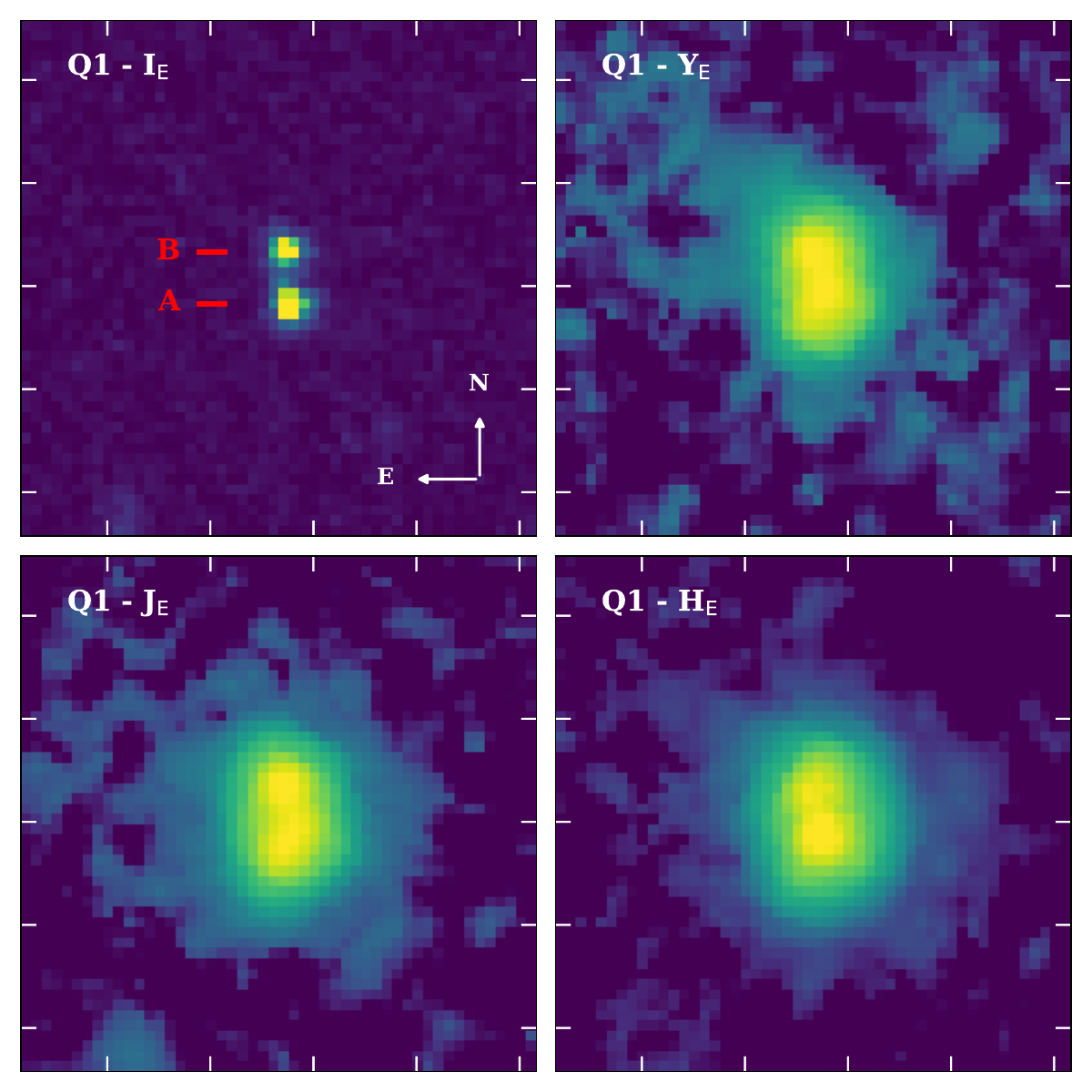} \hfill
    \includegraphics[width=0.45\textwidth]{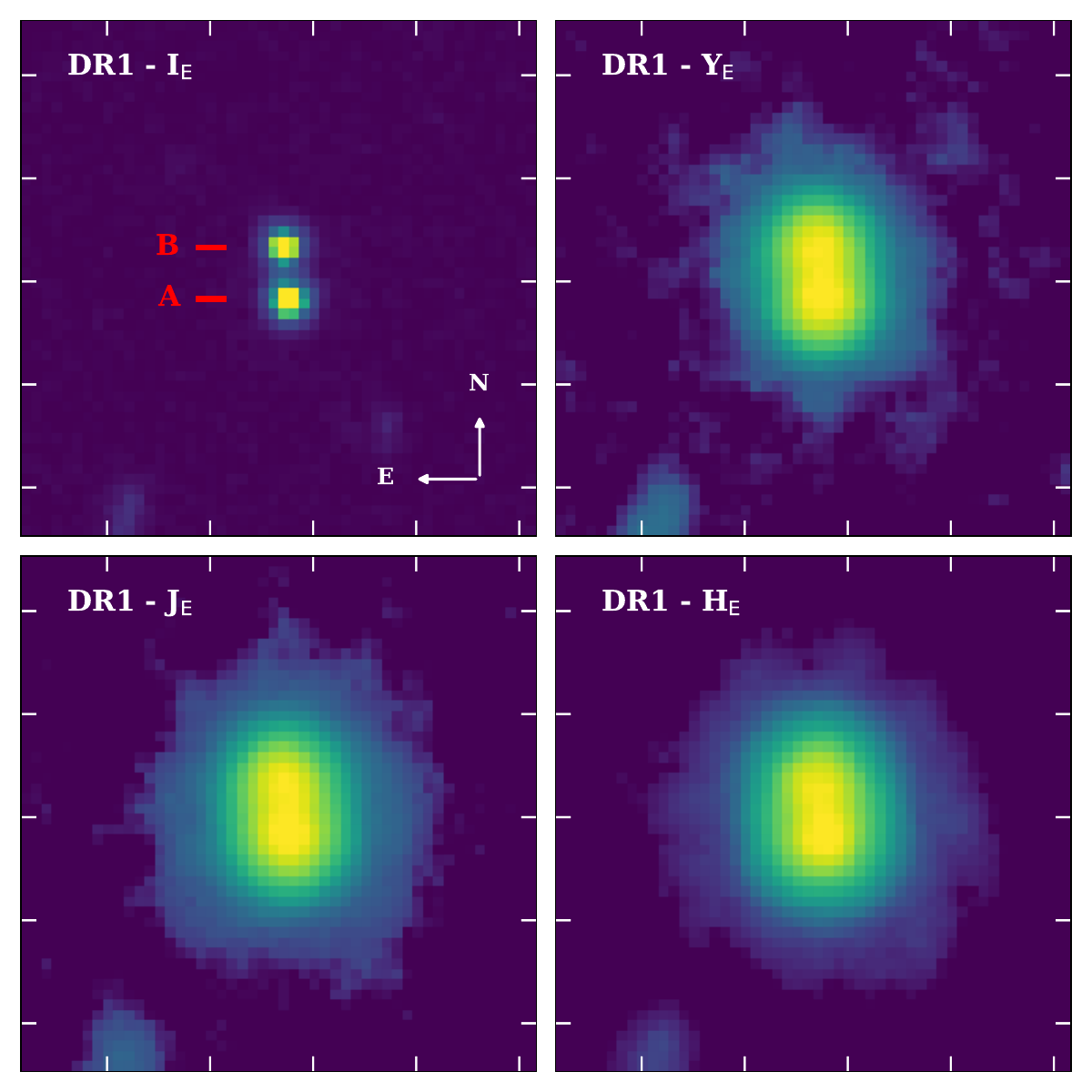}
    \caption{\Euclid\ images of the Euclid\;J1807+66AB binary system across the four photometric passbands:  \IE, \YE, \JE\ and \HE. The left panels display the single-epoch observations from  Q1, while the right panels present the deep, 11--epoch co-added images from  DR1. The binary pair is clearly resolved in both data sets in the VIS images. The primary (A) and the secondary (B) are labeled in the \IE panels. As expected for brown dwarfs, the components are brighter in the near-infrared passbands (\YE, \JE, \HE), whereas they are considerably fainter in the optical band (\IE). All the images have a field of view of 5"×5", with ticks positioned at 1\,arcsec intervals.}
    \label{fig:images}
\end{figure*}

\begin{figure*}[t!]
    \centering
     \includegraphics[width=0.32\textwidth]{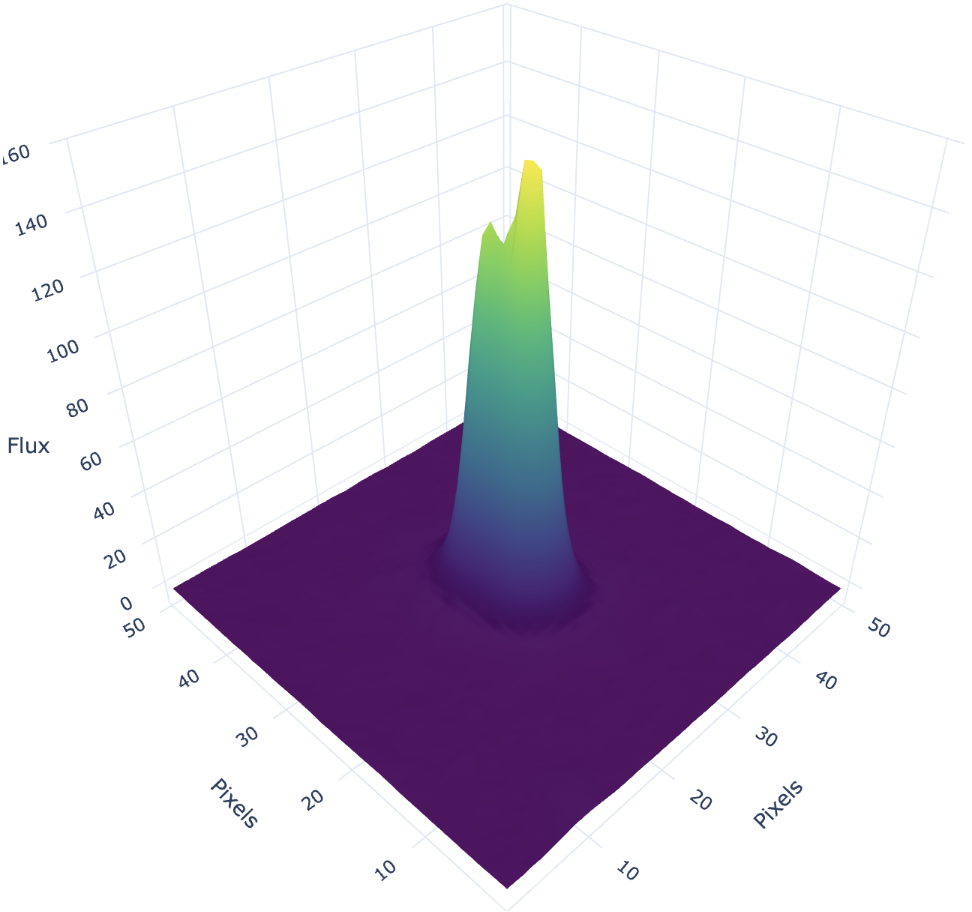} \hfill
    \includegraphics[width=0.32\textwidth]{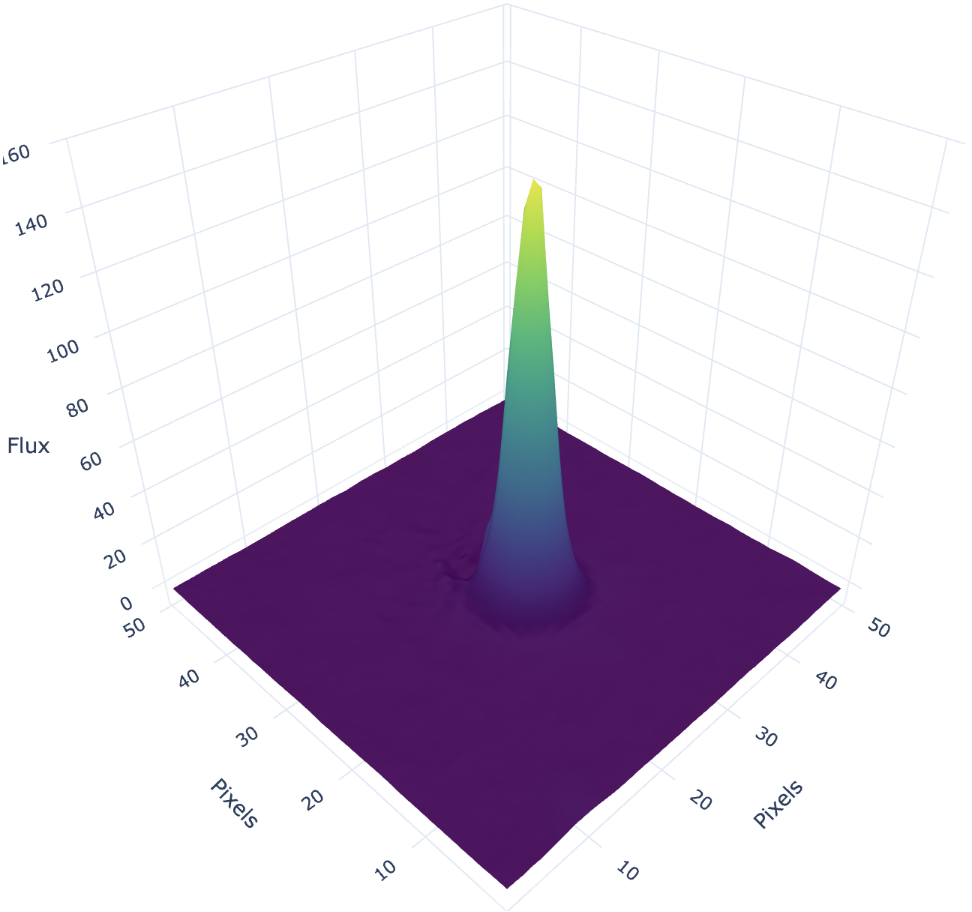} \hfill
    \includegraphics[width=0.32\textwidth]{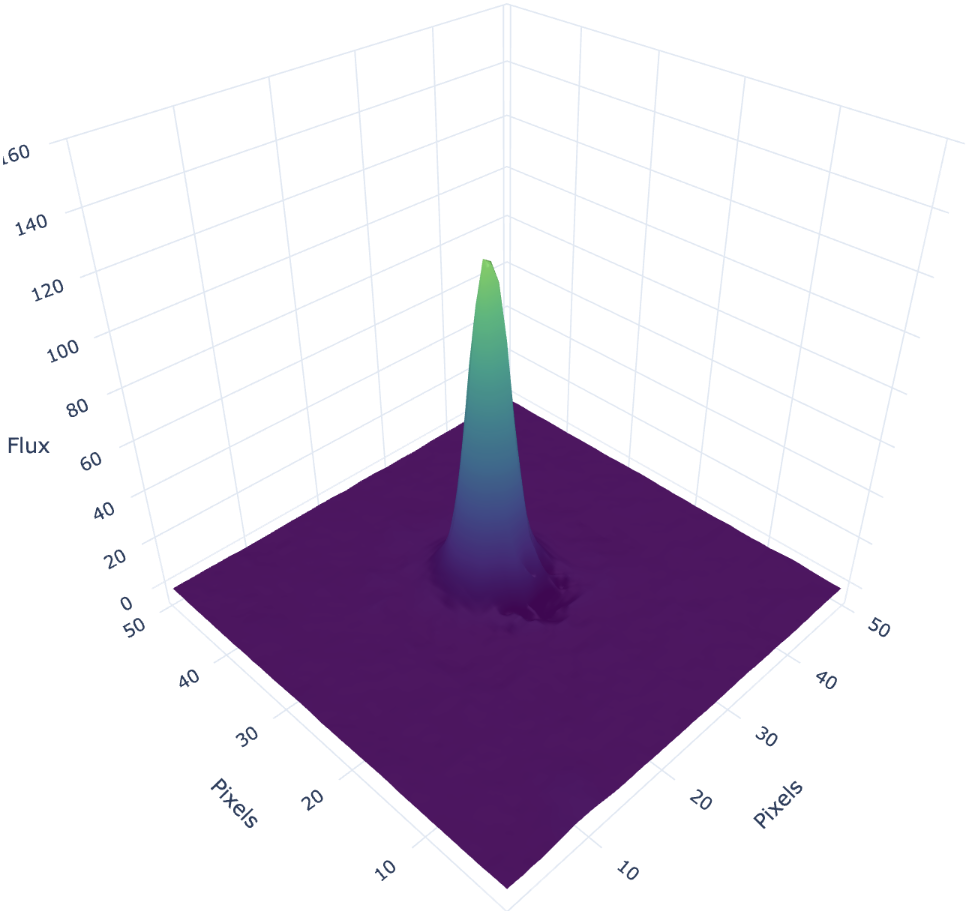}
    \caption{Three-dimensional representation of the PSF before (left) and after applying the PSF subtraction technique to isolate the primary (middle) and the secondary (right) in DR1 - \YE\ image, as an example.}
    \label{fig:PSF_sus_3D}
\end{figure*}


\section{\textit{EUCLID} PHOTOMETRY}
\label{sec:euclid photometry}
\subsection{PSF Deblending}
\label{sec:deblending}

In \Euclid\ images (Fig.~\ref{fig:images}), this binary system appears fully resolved in the visible band, where the components are separated by $\approx5.3$\,pixel ($\approx2.5$\,FWHM), but barely resolved in the near-infrared bands ($\approx1.1$\,FWHM), owing to the differences in the spatial resolution between both instruments. In order to extract the individual photometry of the components we fit two point spread functions (PSFs) simultaneously to each band, and use the best-fit models to isolate each component.

For each band we built an empirical PSF using bright, isolated and unsaturated point-like stars selected by visual inspection. Background-subtracted cutouts ($31\times31$\,pixel for NISP, $21\times21$\,pixel for VIS) were re-centered on their flux centroids, normalized and combined with a pixel--wise median. Stars whose PSF differs from the median of the others by more than three standard deviations or with a low signal--to--noise ratio, were iteratively rejected. 

Within a circular region centered on the binary, the image is modeled as
\begin{equation}
I(x,y)=F_A\,P(x-x_A,\,y-y_A)+F_B\,P(x-x_B,\,y-y_B)+b\,,
\label{eq:model}
\end{equation}
where $P$ is the PSF, $F_A$ and $F_B$ the fluxes of the primary and secondary, and $b$ a constant background. The fluxes and background are solved by linear least squares and the positions by bounded non-linear least squares. In VIS, where the binary is resolved, the four coordinates are well fitted. Owing to the lower spatial resolution in the NIR bands, the vector joining them is fixed to the VIS value. Finally, the image of each component is obtained by subtracting the best-fit model of its companion from the original image, which preserves the size and astrometry of the mosaic. The efficacy of the procedure is shown in Fig.~\ref{fig:PSF_sus_3D}, which compares the original blended profiles of the system to the isolated point spread function of a single component. We measured an  angular separation of $0.527\pm0.002$\,arcsec with the double PSF fitting.

\subsection{Aperture Photometry and Calibration}
\label{sec:photometric_analysis}

We extracted the photometry of the isolated components using circular apertures of 4\,pixel radius for the  optical band and 10\,pixel for the near--infrared bands ($\sim2$\,FWHM). The sky background was estimated by the sigma--clipped median in a surrounding annulus, with an inner radius 12\,pixel larger than the aperture and a width of 0.5\,pixel. 
Since the images are resampled and co-added, the noise in neighboring pixels is correlated among them. In contrast, the formal flux error, which assumes independent pixels, underestimates the real one. We, therefore, measured the dispersion of the background in 300 apertures of identical geometry placed at random empty positions of the same image. Then, we adopted the largest of the two errors as $\sigma_F$ and derived the statistical error as $\sigma_{\rm stat}=(2.5/\ln10)\,\sigma_F/F$. 

We performed a relative photometric calibration using a sample of local reference stars within the 2.3\,-\,arcmin field of view, selected from the \Euclid\ catalog. They were selected on the basis of: a point-source morphology (\texttt{point$\_$like$\_$prob\,$\ge$\,0.8}); brighter and unsaturated (a catalogued magnitude between 18 and 20 for each band); no other catalogued object within 2\,arcsec; and a Gaussian-profile FWHM within 1.7--2.5\,pixel in VIS and 4--6\,pixel in NISP. We performed identical aperture photometry on these stars and derived the zero point of each. The zero point of each image is the median of the ${\rm ZP}_i$ after iterative 2.5$\sigma$ clipping, with the uncertainty $\sigma_{\rm ZP}$ of the median. The magnitude of each component is $m={\rm ZP}+m_{\rm inst}$, with $m_{\rm inst}=-2.5\log_{10}[(F/10^{6})/3630.78]$.~\footnote{\url{https://euclid.esac.esa.int/dr/q1/dpdd/}}

We estimated the systematic uncertainty of the deblending with an injection–recovery test. In each band, we injected 300 synthetic binaries into blank regions of the same image, using the separation vector and component fluxes of the fitted pair. In order to reproduce the PSF mismatch of the real case, each component was injected with the PSF of a different field star from the sample we utilized for the PSF modeling, while the fit used the median PSF of the remaining stars. In each trial, the initial positions were randomly perturbed and the injected PSFs received a common random deformation. The components were recovered with the same procedure applied to the real pair. For each component, we adopted as systematic uncertainty the dispersion, in magnitudes, of the recovered-to-injected flux ratio over the 300 trials. The total uncertainty combines three terms in quadrature: $\sigma_{\rm stat}$, $\sigma_{\rm ZP}$ and $\sigma_{\rm sys}$. 

These measurements are summarized in Table~\ref{tab:RESULTS_PHOT}, which shows the apparent magnitudes of the primary and secondary components across the four \Euclid\ passbands (\IE, \YE, \JE, and \HE). We report the results obtained independently from the Q1 single--epoch data and the DR1 stacked images in order to evaluate the consistency and depth of the observations. The magnitudes derived from Q1 and DR1 agree in all bands and for both components. The Q1 uncertainties are up to 4 times larger. The total errors are dominated by the systematic term rather than the statistical flux error or the zero point error, which are below 0.02\,mag and 0.015\,mag, respectively, in both data sets. Despite the large uncertainties, we use our own photometry as the \Euclid\ catalog photometry is flagged as blended. 

\begin{table}
\centering
\caption{Apparent AB magnitudes of the primary and secondary components in the four \Euclid\ bands, measured in the Q1 and DR1 data.}
\label{tab:RESULTS_PHOT}

\setlength{\tabcolsep}{7pt} 

\begin{tabular}{l  l  c  c}
\hline\hline
\noalign{\smallskip}
Data & Band & Euclid\;J1807+66A & Euclid\;J1807+66B \\
\noalign{\smallskip}
\hline
\multirow{4}{*}{Q1} & \IE & $24.24\pm0.08$ & $24.61\pm0.16$ \\
 & \YE & $21.0\pm0.2$ & $20.9\pm0.2$ \\
 & \JE & $20.4\pm0.2$ & $20.4\pm0.2$ \\
 & \HE & $19.8\pm0.2$ & $20.4\pm0.4$ \\
\hline
\noalign{\smallskip}
\multirow{4}{*}{DR1} & \IE & $24.20\pm0.02$ & $24.49\pm0.04$ \\
 & \YE & $20.97\pm0.12$ & $21.16\pm0.15$ \\
 & \JE & $20.42\pm0.11$ & $20.69\pm0.13$ \\
 & \HE & $20.06\pm0.13$ & $20.39\pm0.16$ \\
\noalign{\smallskip}
\hline\hline
\end{tabular}
\end{table}
 

\subsection{Color--Color Diagrams}
\label{sec:colors}

\begin{figure*}
\centering
\includegraphics[width=1\textwidth]{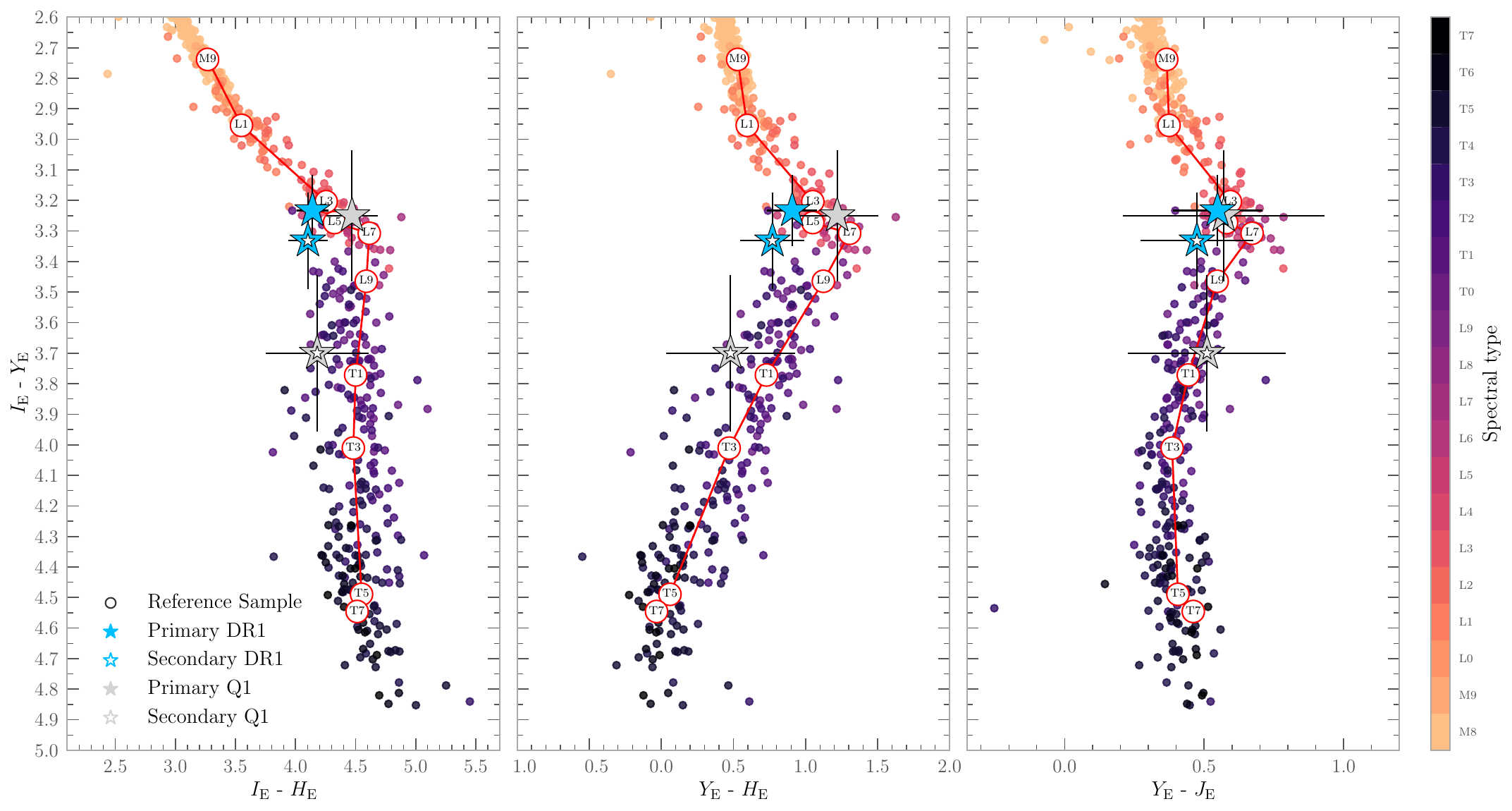}
\caption{Color--Color diagrams in the \Euclid\ bands: $\IE-\YE$ versus $\IE-\HE$ (left), $\YE-\HE$ (center), and $\YE-\JE$ (right). Circles show the reference sample, taken from the catalogs by M. $\hat{Z}$erjal, et al. in prep and \cite{domiguez_tagleDR1}, which are color-coded by spectral type. Blue and gray stars show the primary (filled) and secondary (open) components measured in DR1 and Q1, respectively.}
\label{fig:CC}
\end{figure*}

When projecting the system's components onto various color-color diagrams (Fig. \ref{fig:CC}), both measurements fall consistently within the empirical substellar sequence consisting of several reference objects from the catalogs by M. $\hat{Z}$erjal et al. in prep and \cite{domiguez_tagleDR1}. 

Along the reference sequence, $\IE-\YE$ increases monotonically with spectral type. In contrast, the near-infrared colors span a much narrower range and are not monotonic: $\YE-\HE$ reddens from $\simeq0.4$ in late-M dwarfs to $\simeq1.0$--1.5 in late-L dwarfs and then turns blueward to $\simeq0$ in T dwarfs, while $\YE-\JE$ shows the same behavior with a much smaller amplitude. This turn is the expected signature of the L/T transition, where the $Y$ and $J$ fluxes increase while the $H$ flux keeps declining as the condensate clouds clear (\citealp{Marley_2010}, \citealp*{Dupuy&Liu_2012}). Therefore, $\IE-\YE$ is the main discriminant of spectral type, and it breaks the degeneracy of $\YE-\HE$ between late-L and T dwarfs.

The DR1 values for both components lie on the L--dwarf locus and close to each other, with $\IE-\YE\simeq3.2$--3.3 and $\YE-\HE\simeq0.8$--0.9, corresponding to late-L and L/T transition types. The secondary is slightly redder in $\IE-\YE$ and bluer in $\YE-\HE$ and $\YE-\JE$ than the primary, however the differences are within the uncertainties. Using the Q1 colors, the primary would be in the late--L region, and the secondary, which is less constrained, in the L/T transition.

The agreement between Q1 and DR1 colors is acceptable, considering the uncertainties in the Q1 values. We adopt the DR1 photometry as the reference and use Q1 as a consistency check. The DR1 colors are consistent with a late--L dwarf and an L/T transition dwarf, but they do not allow us to assign individual spectral types to better than 2 subtypes.


\section{\textit{EUCLID} ASTROMETRY} \label{sec:astrometric analysis}

\subsection{Proper Motion and Parallax}
\label{sec:proper motion and parallax}

We measured the astrometry of the two components from the \IE--band images of all the observed epochs (11 in total), in which the binary pair is resolved. In each image, the centroid of each component was obtained by fitting a two-dimensional elliptical Gaussian. The uncertainty of each centroid was taken from the covariance matrix of the fit. The proper motions and the parallax were derived simultaneously from the positions of both components. The position of each component was modeled as a function of time by: 
\begin{align}
    \alpha(t)\cos\delta &= \alpha_0\cos\delta + \mu_{\alpha^{*}}\,(t - t_0) + \varpi\,\Pi_{\alpha}(t), \nonumber \\
    \delta(t)           &= \delta_0 + \mu_{\delta}\,(t - t_0) + \varpi\,\Pi_{\delta}(t),
    \label{eq:astrometric_model}
\end{align}
where $(\alpha_0, \delta_0)$ is the reference position at the mean epoch $t_0$ in the absence of parallax, $(\mu_{\alpha^{*}}, \mu_{\delta})$ is the proper motion (with $\mu_{\alpha^{*}} = \mu_{\alpha}\cos\delta$), $\varpi$ is the parallax, and $\Pi_{\alpha}$ and $\Pi_{\delta}$ are the parallax factors. The parallax factors were computed for the exact time of each image from the position of the observer, which we placed at the L2 Lagrange point. The difference between this approximation and the actual orbit of \Euclid\ around L2 is smaller than one AU, and its effect on the parallax is negligible compared with the uncertainties. Each component has its own $(\alpha_0, \delta_0)$ and proper motion. We did not model the orbital motion of the pair, since the effect is negligible: for a predicted projected separation of $\sim$60\,AU and a total mass of $\sim$0.1\,$M_\odot$, the orbital period is of the order of $10^{3}$\,yr. As the model is linear, it was solved by weighted least squares, and the uncertainties of the parameters were taken from the covariance matrix of the fit.

\begin{figure*}[t!]
    \centering
    \includegraphics[width=1.95\columnwidth]{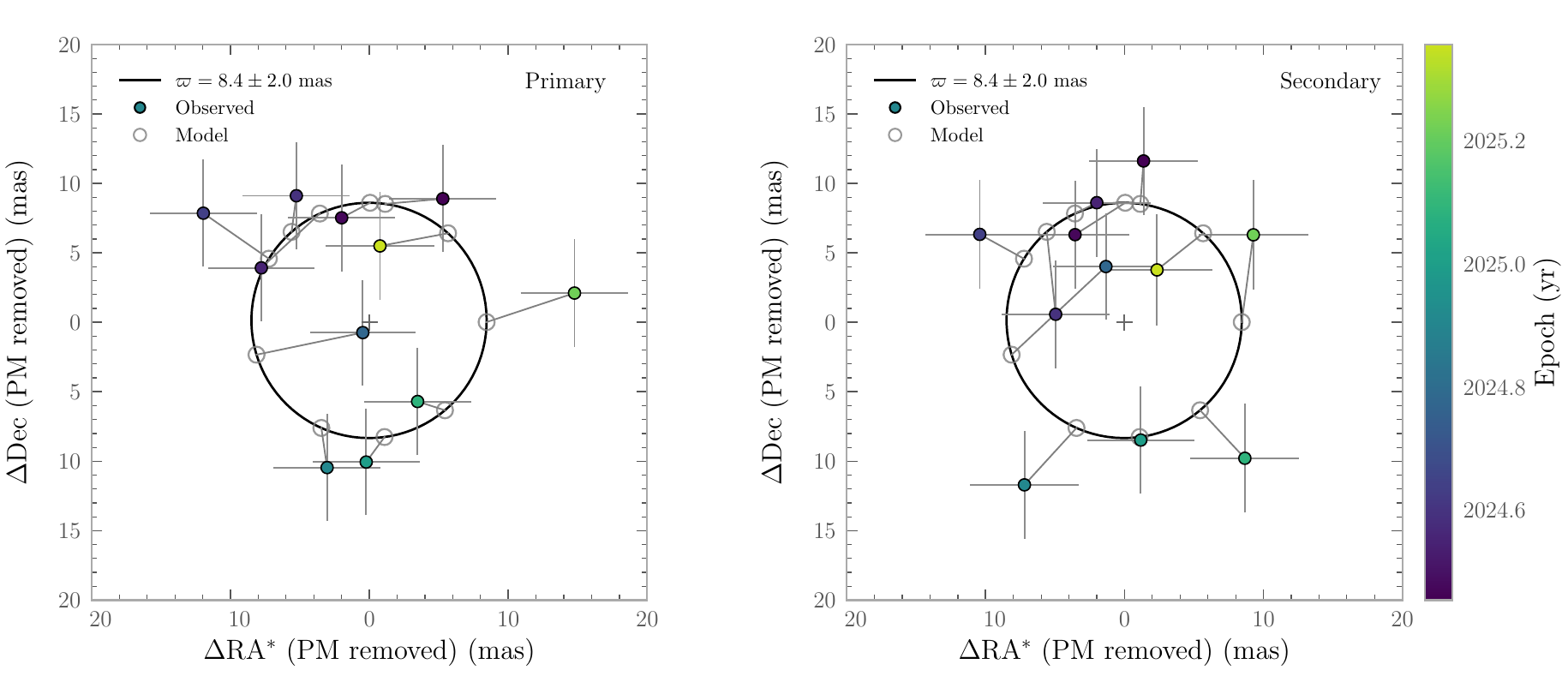}
    \caption{Parallactic motion of the primary (left) and the secondary (right) on the plane of the sky, after subtracting the estimated proper motion of each component. The filled circles are the observed positions with their centroid uncertainties, color--coded by epoch. The black curve is the one--year parallactic path for the parallax of the fit, and the open gray circles are the positions predicted by the model at the same epochs than the observations, both connected to the data by gray lines.}
    \label{fig:parallax_plane}
\end{figure*}

\begin{figure*}[t!]
    \centering
    \includegraphics[width=2\columnwidth]{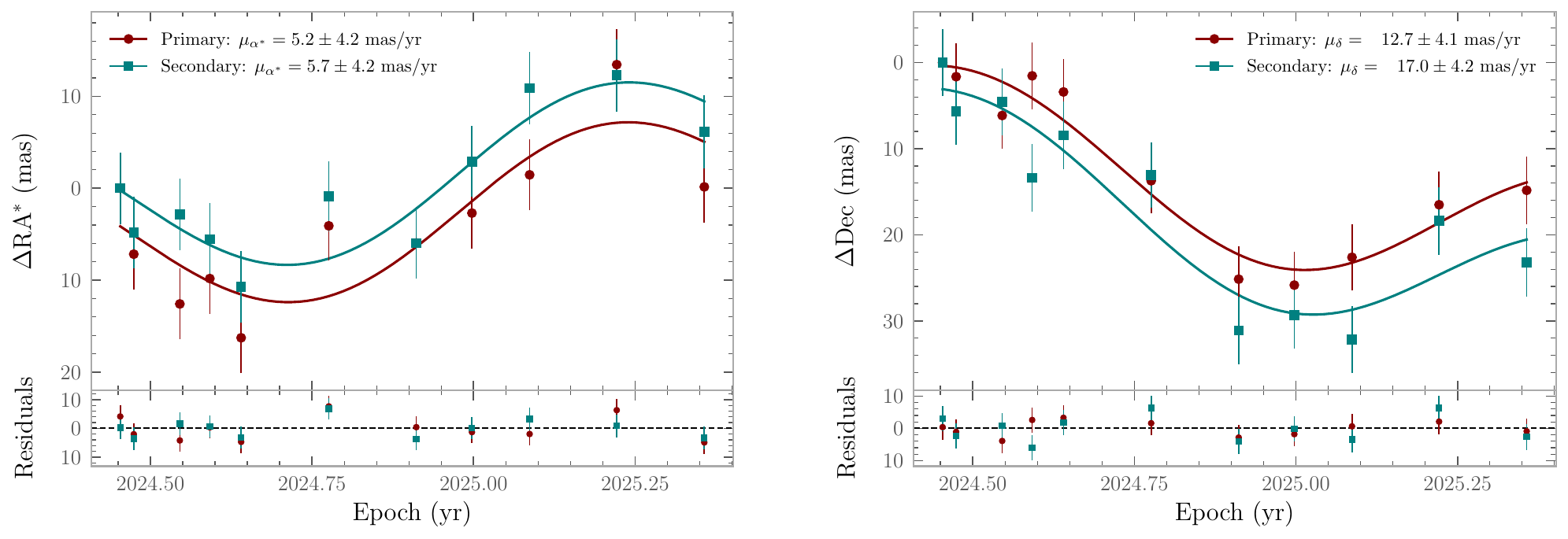}
    \caption{Astrometric positions of the primary (red circles) and the secondary (teal squares) as a function of time, in right ascension (left) and declination (right), relative to the first--epoch position of each component.  The solid lines are the  model of the fit, which combines the proper motion of each component with a common parallax. The residuals with the models are shown in the lower panels.}
    \label{fig:parallax_time}
\end{figure*}

\begin{table*}
\centering
\caption{Measured Astrometric Parameters of the Binary Components and the System.}
\label{tab:RESULTS_ASTROMETRY}
\setlength{\tabcolsep}{7pt}
\begin{tabular}{@{\hspace{0.5cm}}l @{\hspace{2cm}} c @{\hspace{2cm}} c @{\hspace{2cm}} c @{\hspace{0.5cm}}}
\hline\hline
\noalign{\smallskip}
 & Euclid\;J1807+66A & Euclid\;J1807+66B & Euclid\;J1807+66AB \\
\noalign{\smallskip}
\hline
\noalign{\smallskip}
$\alpha$ (deg) & 271.9340965 (7) & 271.9341292 (8) & -- \\
$\delta$ (deg) & 66.7146706 (5) & 66.7148164 (5) & -- \\
$\mu_\alpha \cos \delta$ (mas yr$^{-1}$) & $5.2 \pm 4.2$ & $5.7 \pm 4.2$ & -- \\
$\mu_\delta$ (mas yr$^{-1}$) & $-12.7 \pm 4.1$ & $-17.0 \pm 4.2$ & -- \\
\noalign{\smallskip}
\hline
\noalign{\smallskip}
Distance (pc) & -- & -- & $119 \pm 28$ \\
Parallax (mas) & -- & -- & $8.4 \pm 2.0$ \\
Ang. Sep. (arcsec) & -- & -- & $0.527 \pm 0.002$ \\
Proj. Sep. (AU) & -- & -- & $63 \pm 15$ \\
\noalign{\smallskip}
\hline\hline
\end{tabular}
\end{table*}

The parallax was fitted in common to both components, assuming they are at the same distance. From this fit we get a value of $8.4 \pm 2.0$\,mas.  Fig.~\ref{fig:parallax_plane} shows the parallax model for a year (i.e., the movement isolated from proper motion), along with the position of the components. The proper motions of the fit are $\mu_{\alpha}\cos{\delta} = 5.2 \pm 4.2$\,mas\,yr$^{-1}$ and $\mu_{\delta} = -12.7 \pm 4.1$\,mas\,yr$^{-1}$ for the primary, and $\mu_{\alpha}\cos{\delta} = 5.7 \pm 4.2$\,mas\,yr$^{-1}$ and $\mu_{\delta} = -17.0 \pm 4.2$\,mas\,yr$^{-1}$ for the secondary. These values are also listed in Table \ref{tab:RESULTS_ASTROMETRY}. Fig.~\ref{fig:parallax_time} shows how the models (i.e., the combination of the proper motion with the parallax) fit for each component. These values are relatively small, but the proper motion of both components agree with each other within the uncertainties at 
$1\sigma$ level and deviate from null motion by more than $3\sigma$, indicating a common proper motion. Their parallax also agrees, 
as expected for a physically bound system. The binding is further supported by the small angular separation.

\subsection{Trigonometric Distance and Separation}
\label{subsect:distance}

We estimated the distance from the estimated parallax, $d = 1/\varpi$, with $d$ in pc when $\varpi$ is in arcsec. Its uncertainty was propagated linearly from that of the parallax. This yields $d = 119 \pm 28$\,pc.

The 11 epochs span $\sim$0.9\,yr, i.e. most of a parallactic cycle, so the parallax does not degenerate with the proper motion. The signal is also apparent in the data: the declination of both components decreases until $\sim$2025.0 and then partially recovers, a curvature that deviates from a purely linear motion (Fig.~\ref{fig:parallax_time}), and the positions, once the proper motion is removed, are consistent with the modeled parallactic path (Fig.~\ref{fig:parallax_plane}). Moreover, the resulting distance is consistent, within $1\sigma$, with the spectrophotometric distances derived in Sect.~\ref{subsect:Spectrophotometric distances}, which are independent of the astrometry. We note, however, that this is a detection of moderate significance, based on a limited number of epochs, and that future observations will improve the precision of both the parallax and the distance.

The projected physical separation was computed using the angular separation $\theta = 0.527 \pm 0.002$\,arcsec, measured on the stacked DR1 image by double PSF fitting. This yields a projected separation of $s = 63 \pm 15$\,AU, with the uncertainty linearly propagated. These separations along the rest of the astrometric results for the system are listed in Table \ref{tab:RESULTS_ASTROMETRY}.

This projected separation is well above the $\sim$20\,AU beyond which field brown dwarf binaries are rare, and places Euclid\;J1807+66AB within the range of the wide field systems known so far. As this is a projected separation, the true semi-major axis is likely somewhat larger.


\section{SPECTROSCOPIC ANALYSIS} \label{sec:spectral analysis}

\begin{figure*}[!htbp]
     \centering
     \includegraphics[trim={2cm 0 2cm 0}, 
     width=1\textwidth]{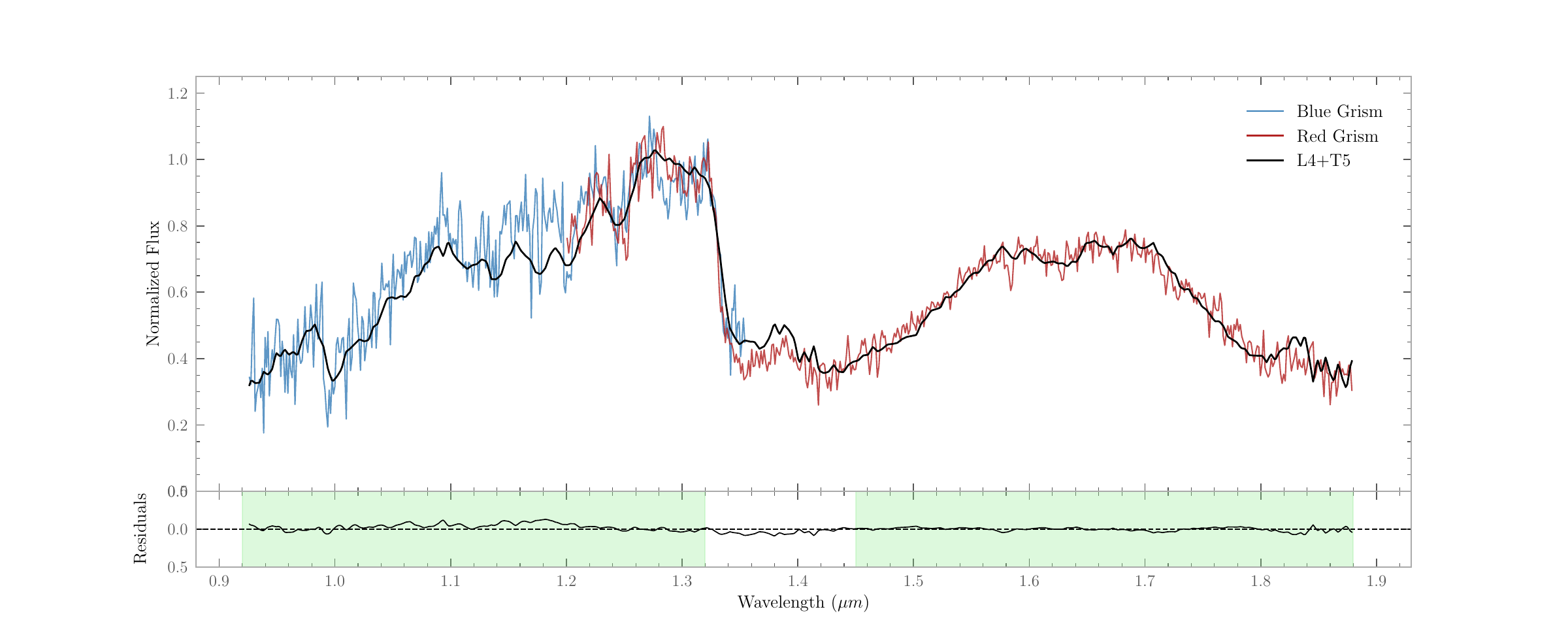} \hfill
     \includegraphics[trim={2cm 0 2cm 0}, width=1\textwidth]{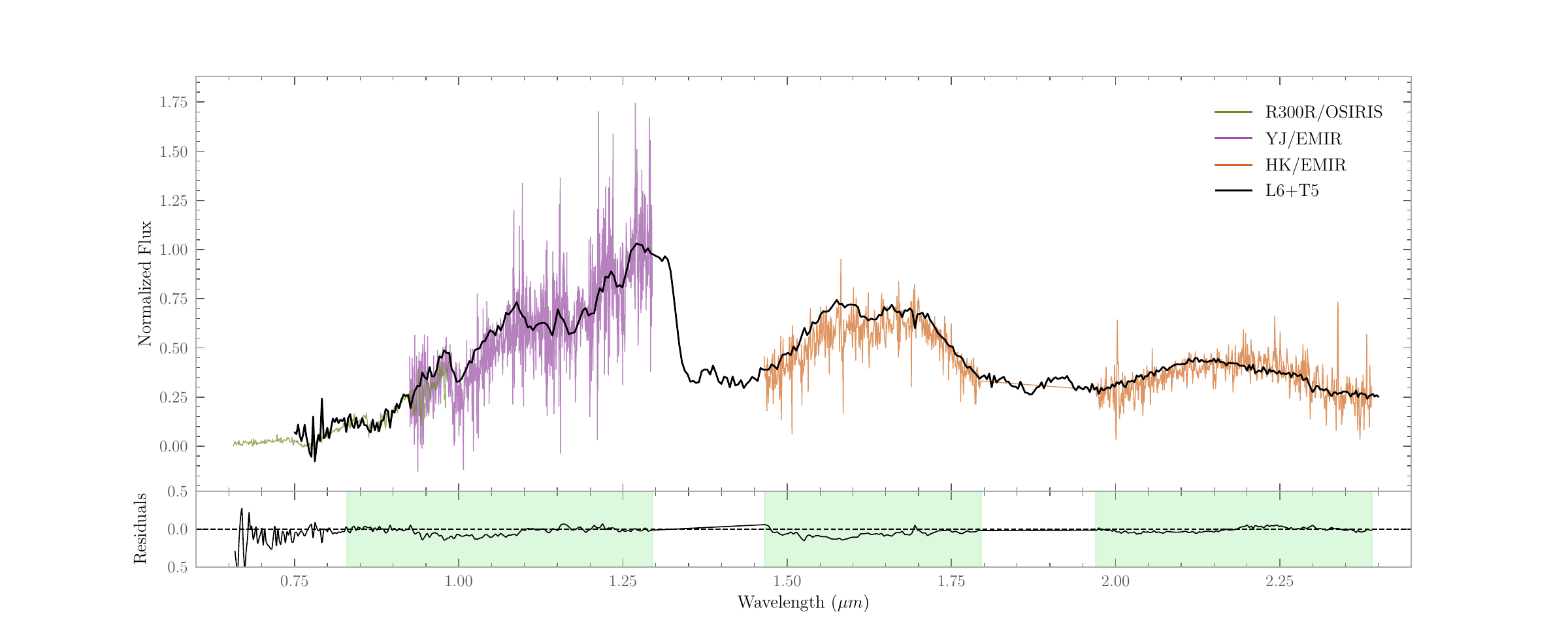}
     \caption{Combined \Euclid\ and GTC spectra of the binary with the synthetic fit. Data from the red and blue grisms of  \Euclid\  are represented by red and blue points, respectively. Data from the OSIRIS+/R300R, EMIR/YJ, and EMIR/HK grisms are presented as green, purple and orange, respectively. The synthetic binary template that best fits the observed spectra in each case is shown as a solid black line. All spectra have been normalized to unity in the spectral window 1.26\,$-$\,1.30\,\microns. The residuals from the fit are shown below each main panel. The pale green shaded areas in the residual plots indicate the specific wavelength ranges used to calculate the fit metrics.}
     \label{fig:spectral_clas}
\end{figure*}

As we described in Sect. \ref{sec:data},  \Euclid\ DR1 include spectra obtained with the red and blue grisms. To correct the flux offset between grisms, which may arise from a larger background or cross--contamination in the blue--grism spectra \citep{domiguez_tagleDR1}, we shifted the blue--grism spectrum to match the red--grism one by adding a constant flux offset, and then joined them into a single DR1 spectrum. This shift was computed as the median of the flux difference (red minus blue) in the wavelength range where they overlap. The three GTC spectra, EMIR/\textit{YJ} and EMIR/\textit{HK} and OSIRIS/\textit{R300R} grisms, overlap with the merged DR1 spectrum. We therefore scaled each of them to DR1 by multiplying it by a scale factor, computed as the median of the flux ratio between both spectra in the wavelength range where they overlap. Finally, all the resulting spectra (\Euclid\ DR1, and GTC) were normalized in the interval 1.26\,$-$\,1.30\,\microns, which lies within the coverage of the datasets.

\subsection{Spectral Classification}
\label{sec:spectral class}

Although the two components are resolved in the \Euclid\ optical images, the NIR spectra are a blend of both objects. We therefore classified the system by fitting the observed spectra with a grid of synthetic binary templates. The templates were built by combining pairs of spectral standards from the SpeX Prism Spectral Library\,\footnote{SpeX Prism Specral Libraries website\ \url{https://cass.ucsd.edu/~ajb/browndwarfs/spexprism/library.html}} \citep{Burgasser2014}, with the secondary cooler than the primary. Each spectrum was normalized to its median flux in the 1.26\,$-$\,1.30\,\microns\ interval (i.e.,  same as for the observed spectra). The spectra of each pair were added with weights proportional to their $J_{\rm E}$--band fluxes, which were computed from the absolute magnitude--spectral type relations for field objects of \citet{Sanghi_2024}. WE follow the assumption that the system is physically bound as demonstrated in Sect. \ref{sec:proper motion and parallax}. These relations have an intrinsic scatter of $\sim$0.45\,mag in $J_{\rm E}$, which translates into an uncertainty in the flux ratio of each pair, and hence in the weights; this effect is larger across the L/T transition, where the scatter increases.

Firstly, given that the SpeX Prism spectra have a nominal resolution of $R\approx120$, we degraded the \Euclid\ and GTC spectra to this resolution by convolving them with a Gaussian kernel of wavelength-dependent width, propagating the uncertainties. Subsequently, each template was evaluated with the chi--square, $\chi^2_{\rm \nu}$, computed only in wavelength windows free of strong telluric absorption, and where the templates have an adequate S/N ratio (green shaded areas in Fig.~\ref{fig:spectral_clas}). The \Euclid\ and GTC spectra were fitted independently, ranking the templates of the grid for each of them. 

\begin{figure}[t!]
    \centering
    \includegraphics[width=0.45\textwidth]{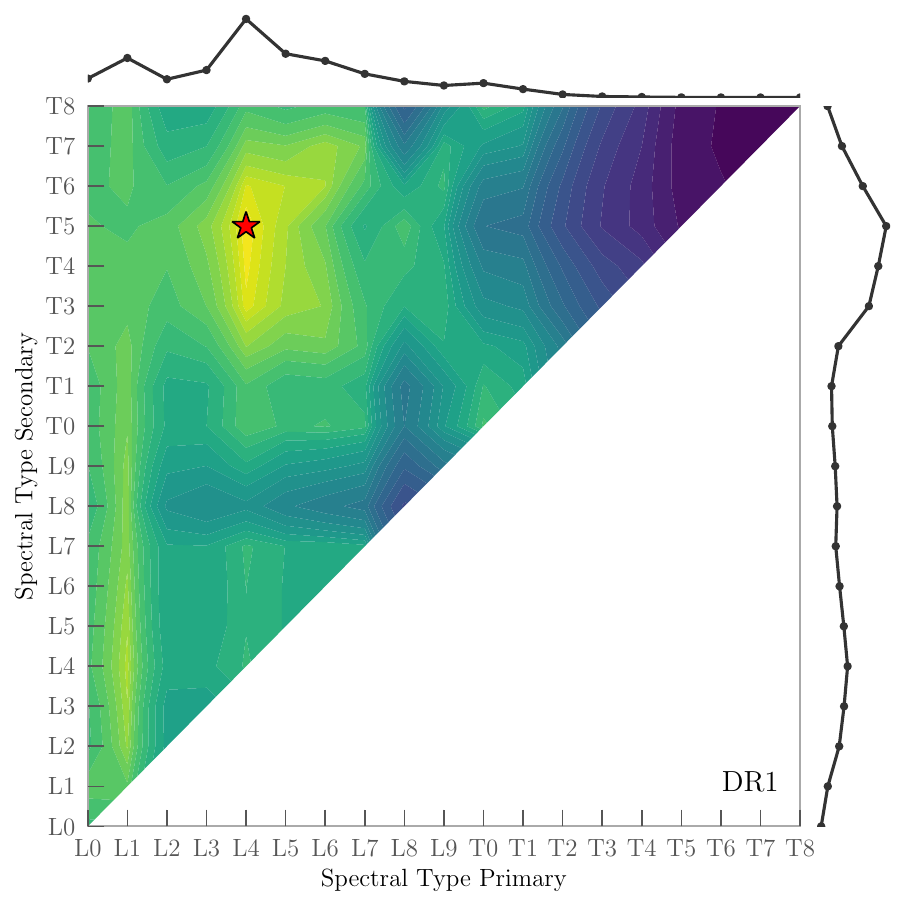} \hfill
    \includegraphics[width=0.45\textwidth]{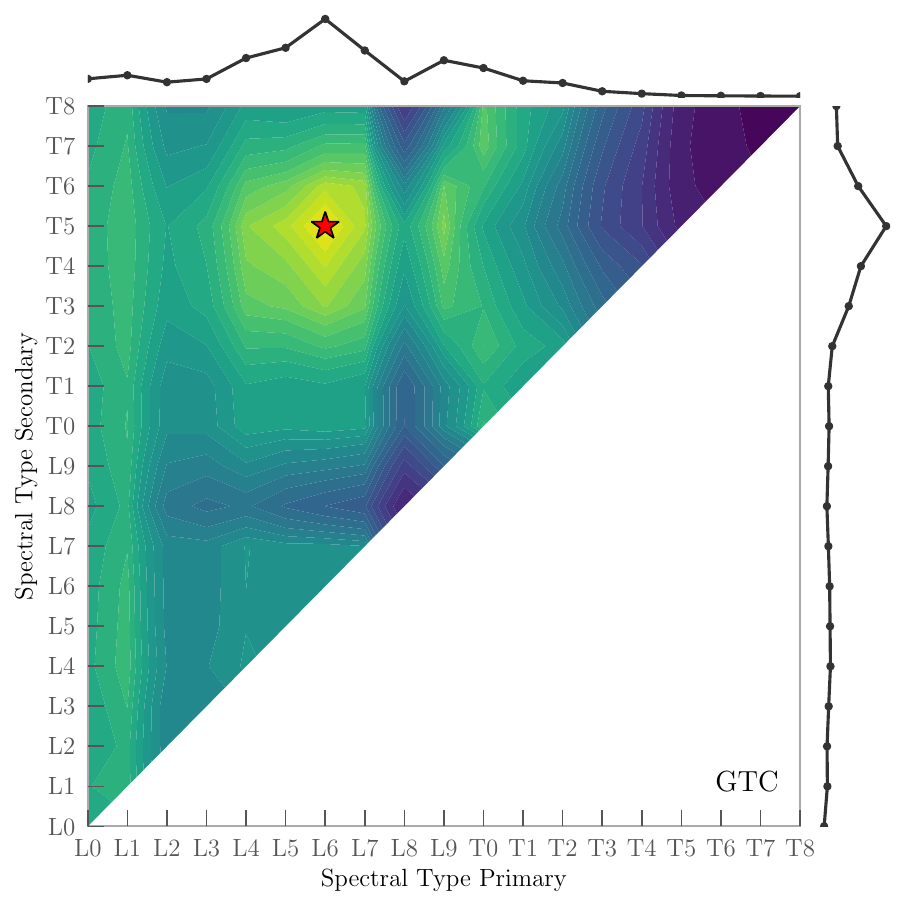}
    \caption{Contour plots of the $\chi^2_{\rm red}$ values for the fit to binary template of the \Euclid\ DR1 spectrum (top panel) and GTC one (bottom panel). The red star mark the best fit and the side panels show the profile of each component for this fit.}
    \label{fig:SpT1_SpT2}
\end{figure}

For the \Euclid\ DR1 spectrum, the minimum $\chi^2_{\rm \nu}$ value is obtained by combining an L4 and a T5 for the primary and secondary components, respectively. For the GTC spectrum we get L6 for the primary and T5 for the secondary. These best--fits are shown in Fig.~\ref{fig:spectral_clas} with the observed spectra. The $\chi^2_{\rm \nu}$ are shown in Fig.~\ref{fig:SpT1_SpT2}, as a function of the spectral type combinations for both spectra. From this figure, we can observe that the best solutions yield a spectral type for the primary ranging between L3 and L7, and for the secondary, between T2 and T7.

\begin{figure}[t!]
    \centering
    \includegraphics[width=0.47\textwidth]{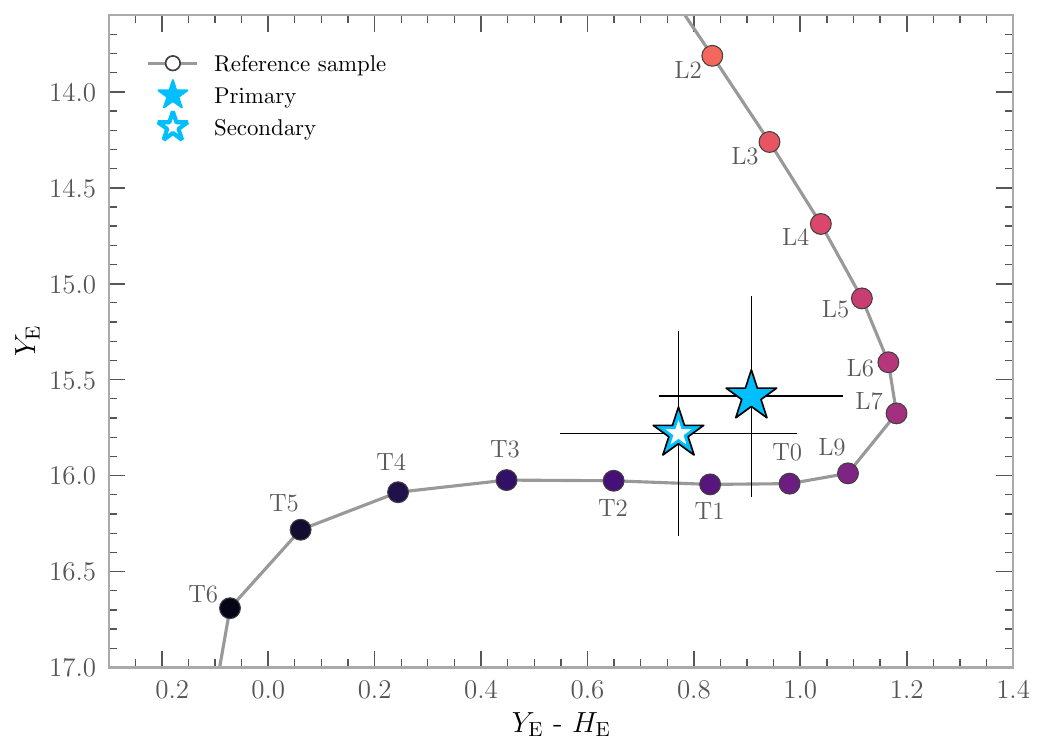}
    \caption{Color–magnitude diagram of M$_{\YE}$ versus \YE--\HE. The grey line connects the reference sample, one point per spectral type, built from the absolute magnitude--spectral type relations of \cite{Sanghi_2024}. The filled and open blue stars show the primary and secondary components of the binary from \Euclid\ DR1 photometry.}
    \label{fig:Mabs_vs_SpT}
\end{figure}

\begin{figure*}[t!]
    \centering
    \includegraphics[width=0.95\textwidth]{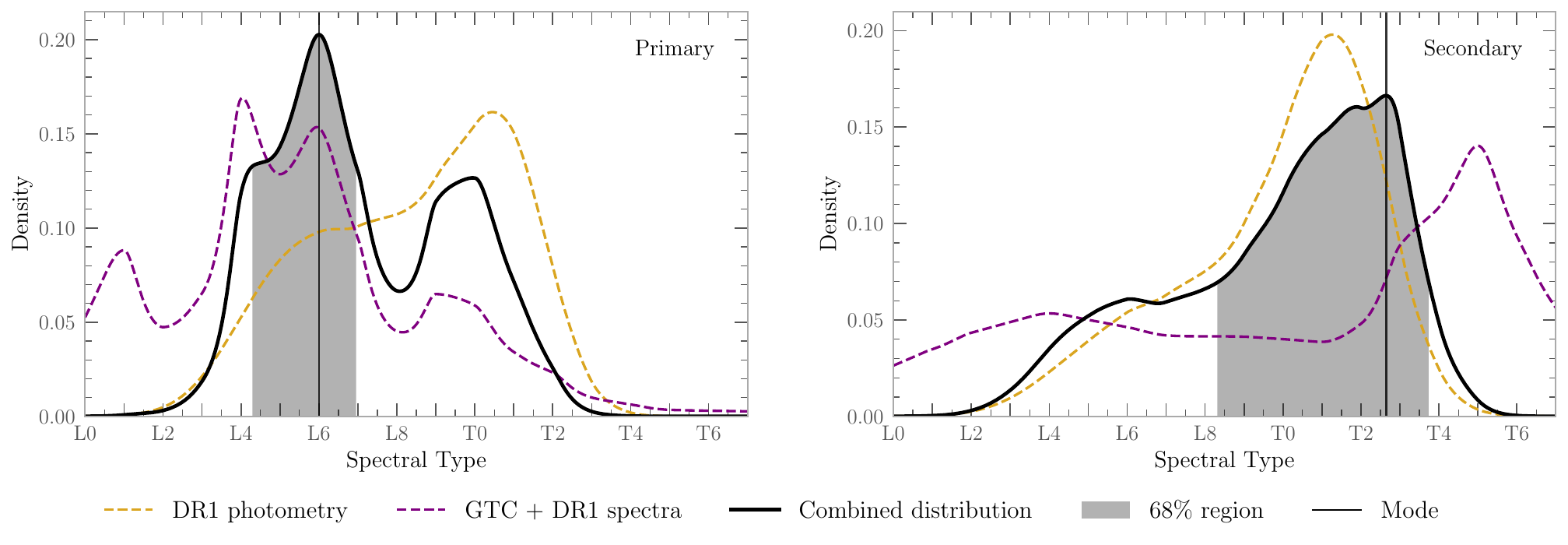}
    \caption{Probability density of the spectral type of the primary component (left) and the secondary (right). The dashed lines represent the distribution from DR1 photometry and average of the DR1 and GTC spectral distributions. The solid line is the combined distribution, marginalized over the other component. The gray region encloses 68\% of the combined distribution around its mode (vertical line).}
    \label{fig:Density_distr}
\end{figure*}

We combined three estimations on the spectral type of each component (the GTC spectrum, the DR1 spectrum, and the DR1 photometry), each expressed as a probability distribution over spectral types. For the spectra, we converted the $\chi^2_{\rm \nu}$ of the template fits into a probability proportional to $1/\chi^2_{\rm red}$. It was interpolated between types and using every type for which the fit was computed. For the photometry, we compared $M_{Y_E}$ and $Y_E-H_E$ of both components with the reference sample using a joint Gaussian likelihood that includes the intrinsic scatter of the sequence, the photometric errors, and the distance uncertainty. Fig.~\ref{fig:Mabs_vs_SpT} illustrates this comparison, showing that, taking into account the photometry, the primary range extends approximately from L5 to T1 and the secondary range from L9 to T3. The $M_{Y_E}$ for the components were derived using the apparent magnitudes and trigonometric distances. As both spectra were fit with the same templates, their errors are not independent, therefore we averaged their distributions with equal weights, multiplied the result by the photometric likelihood, and marginalized over the other component. We adopt the mode of the resulting distribution. As its uncertainty we take the 68\% highest-posterior-density region of the peak that contains the mode, ignoring any secondary peak, so that the interval is contiguous to the mode (Fig.~\ref{fig:Density_distr}).

The adopted spectral types are L6$_{-2}^{+1}$ for the primary and T3$_{-5}^{+1}$ for the secondary. The primary is subsequently classified as a late--L dwarf. For the secondary, the photometry gives estimations for earlier types, placing the secondary at the L/T transition.

\subsection{Spectrophotometric Distances}
\label{subsect:Spectrophotometric distances}
We derived spectrophotometric distances for each component independently, using the \Euclid\ DR1 photometry and the adopted spectral types. The absolute magnitudes in the \YE, \JE, and \HE\ bands were computed with the empirical polynomial relations of \cite{Sanghi_2024}, which calibrate these magnitudes as a function of spectral type between M6 and T9. We adopted the relations calibrated for field--age objects, assuming the system is not young since there is no evidence of youth in the spectrum and the system does not show a young kinematic. The uncertainty of each absolute magnitude combines the rms scatter of the corresponding relation (0.47, 0.45, and 0.44\,mag for \YE, \JE, and \HE, respectively) with the uncertainty in the spectral type, propagated through the derivative of the polynomial.

For each band, the distance was obtained from the distance modulus. The adopted distance for each component of the system is the mean of the three band values. The uncertainties were propagated to first order, treating the photometric errors and the rms scatter of the relations as independent between bands. The error in the spectral type, in contrast, is common to the three bands, so we included the resulting covariance between $M_{Y_{\rm E}}$, $M_{J_{\rm E}}$, and $M_{H_{\rm E}}$ in the uncertainty of the mean distance. 

We obtain spectrophotometric distances of $136^{+40}_{-25}$\,pc for the primary and $100^{+26}_{-13}$\,pc for the secondary. Both spectrophotometric distances are consistent between them and with the trigonometric distance of $d = 119 \pm 28$\,pc derived in Sect.~\ref{sec:astrometric analysis}, so they provide an independent consistency check for both the astrometric distance and the adopted spectral types.

\subsection{Spectral Features of the Blended Spectrum}

\begin{figure*}[!htbp]
    \centering
    \includegraphics[trim={2cm 0 2cm 0}, 
     width=1\textwidth]
    {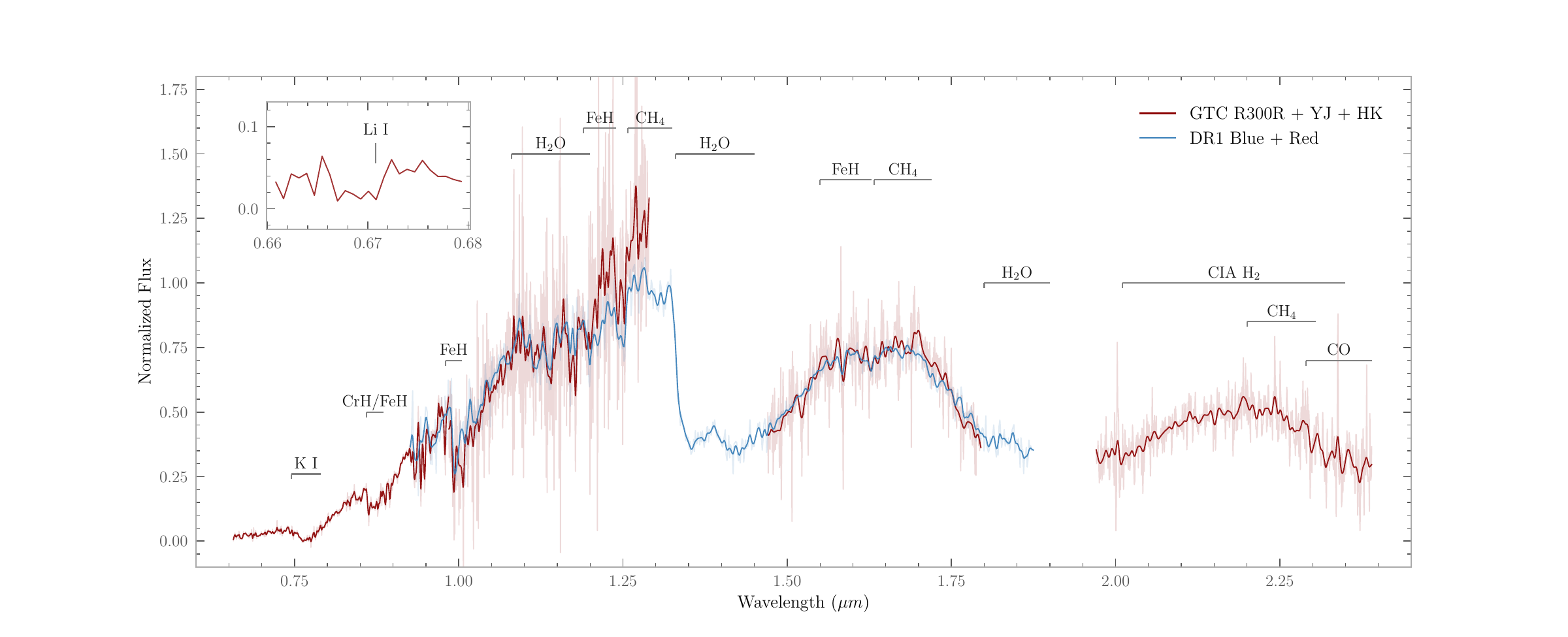}
    \caption{Comparison and analysis of the observed spectra. The smoothed GTC and \Euclid\ DR1 spectra are displayed in red and blue, respectively. The corresponding shaded regions represent the original, unsmoothed spectral data. Prominent molecular absorption bands are denoted by horizontal black lines. Inset: A magnified view of the neutral lithium (Li\,{\sc i}) absorption region.}
    \label{fig:spec_analysis}
\end{figure*}

\begin{figure}[t!]
    \centering
    \includegraphics[width=0.5\textwidth]{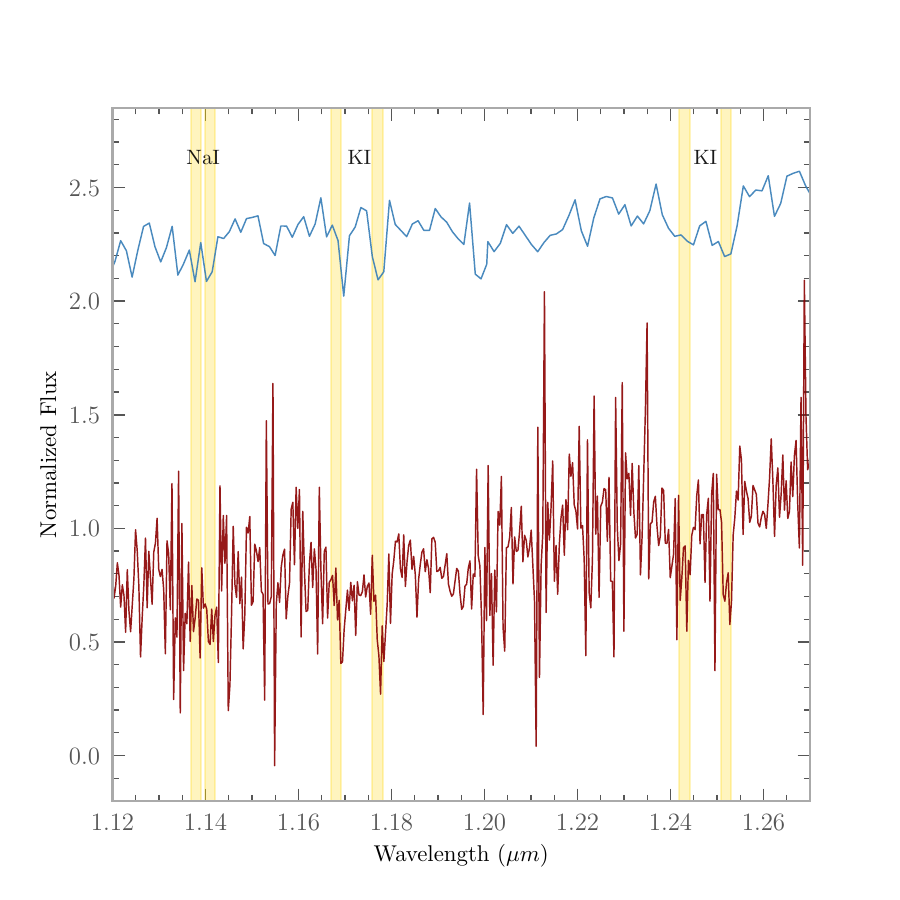}
    \caption{Detailed view of the spectra focusing on the Na\,{\sc i}  and K\,{\sc i}  doublet regions. The spectra have been vertically offset for visual clarity and are presented unsmoothed. The spectra are colored as in Fig. \ref{fig:spec_analysis}: GTC in red and \Euclid\ DR1 in blue.}
    \label{fig:nir_analysis}
\end{figure}

Figure \ref{fig:spec_analysis} presents the spectra of the binary system, comparing the spectra obtained with the DR1 NIR spectrum, and the GTC optical to near-infrared spectrum. While the overall shape is consistent across the datasets, a detailed analysis of the molecular bands and atomic lines reveals the complex contributions of both components, providing independent evidence of the system's nature.

\subsubsection{Molecular Bands}

The spectrum is strongly dominated by molecular absorption. In the optical and near--infrared ranges (0.8$-$1.0\,\microns), the metallic hydride bands of CrH and FeH are clearly detectable. The presence and strength of the FeH bands are clear indicators of L$-$dwarf atmospheres, which confirms the significant luminous contribution of the L$-$type primary at shorter wavelengths \citep{Martin_1999, Kirkpatrick_1999}. 

The peaks observed in the \textit{J} and \textit{H} bands are found to be shaped by the presence of deep H$_2$O absorption bands. It has been established that these absorptions deepen along the L and T sequence \citep{Geballe_2002, Burgasser_2002, Burgasser_2006}. However, the presence of the T$-$type secondary component becomes visible through methane (CH$_4$) absorption bands, which are the defining characteristic of the T spectral class \citep{Cushing_2005, Burgasser_2006}. These CH$_4$ features have been observed to affect the red wings of the \textit{J} and \textit{H} band flux peaks. The GTC \textit{K} band spectrum shows no appreciable depression due to the collision--induced absorption (CIA) of H$_2$, far from the strong suppression characteristic of metal--poor dwarfs \citep{Saumon_2012}. The CO band at and beyond 2.3\,\microns, typical of L dwarfs \citep{McLean_2003, Cushing_2005}, is present, as expected for a late--L dwarf blended with an early--T companion.

\subsubsection{Atomic lines}

The left inset of Fig.\,\ref{fig:spec_analysis} details the optical range around 0.67\,\microns, highlighting the absence of a discernible feature of the spectra of the neutral lithium (Li\,{\sc i} $\lambda$6708\,\AA{}) absorption line at the resolution of the spectra. However, we have estimated  an upper limit of $5\mathrm{\AA}$ in the pseudo equivalent width (pEW) using IRAF. This limit suggests lithium depletion relative to the maximum expected strength for undepleted dwarfs, although incomplete preservation cannot be ascertained securely without considering spectral type, gravity, and atmospheric effects \citep{Martín_2018,Lodieu2015}. 

In the near-infrared, the spectrum exhibits alkali metal lines. Fig. \ref{fig:nir_analysis} shows the range of the spectra where we observe Na\,{\sc i}  doublet at 1.14\,\microns\ and prominent K\,{\sc i}  absorption doublets centered near 1.17\,\microns\ and 1.25\,\microns. The strengthening of these alkali lines is an expected evolutionary characteristic in late-L dwarfs \citep{Kirkpatrick_2010}.


\section{Physical Properties}\label{sec:physical properties}

Low-mass stars and brown dwarfs have fully convective interiors and their photospheric material is efficiently mixed down to the core. Objects more massive than $\approx$\,0.06\,M$_\odot$ reach the core temperature required to burn lithium ($\sim$2.5$\times$10$^{6}$\,K) and therefore deplete it, on a timescale that increases as the mass approaches this limit, whereas less massive objects preserve their initial lithium content \citep{Chabrier1996}. We do not detect the Li\,{\sc i} $\lambda$6708\,\AA{} resonance doublet at the resolution of our spectrum, and we estimate a limit in the pseudo-equivalent width of pEW\,$\lesssim$\,5\,\AA{} in the blended spectrum of the binary. For the cooler secondary, the absence of the line would not necessarily imply depletion, since for colder types lithium is increasingly locked into molecules \citep{Burrows_1999}. The fact that the upper limit for the Li\,{\sc i} is lower than expected for a late L--type object \citep{Martin_2022} suggests that the primary lies above the lithium-burning mass limit and has already depleted a substantial fraction of its lithium.

To determine the fundamental properties of both components, we performed a Bayesian parameter estimation with the nested sampling package \texttt{UltraNest} \citep{Buchner2021}. We compared the observed absolute magnitudes with those predicted by two sets of solar--metallicity evolutionary models: Sonora Diamondback with clouds \citep{morley_2024_12735103}, and ATMO2020 \citep{ATMO2020} extended to higher masses with the BHAC15 models \citep{Baraffe2015}. In this last set (hereafter ATMO2020+BHAC15), ATMO2020 is used up to 0.075\,M$_\odot$ and BHAC15 from 0.08 up to 1.4\,M$_\odot$. The BHAC15 magnitudes are given in the 2MASS Vega system, therefore we converted them to the AB system and then to the \YE, \JE\ and \HE\ bands with the transformations of \citet{Euclid_prepXVIII} (their Eqs.~D.14, D.17 and D.20).

\begin{table}
\centering
\caption{Estimated Parameters of the Binary Components.}
\label{tab:RESULTS}
\setlength{\tabcolsep}{7pt} 
\begin{tabular}{ l  c  c  }  
\hline\hline
\noalign{\smallskip}
 & Euclid\;J1807+66A & Euclid\;J1807+66B   \\
\noalign{\smallskip}
\hline
\multicolumn{3}{l}{Sonora Diamondback} \\
\hline
\noalign{\smallskip}
$T_{\rm eff}$ (K)& $1381^{+132}_{-103}$ & $1333^{+86}_{-88}$ \\
Mass ($M_\odot$) & $0.059^{+0.009}_{-0.017}$ & $0.055^{+0.011}_{-0.016}$  \\
Age (Gyr) & \multicolumn{2}{c}{$1.9^{+2.9}_{-1.1}$} \\
\noalign{\smallskip}
\hline
\multicolumn{3}{l}{ATMO2020+BHAC15} \\
\hline
\noalign{\smallskip}
$T_{\rm eff}$ (K)& $1437^{+97}_{-98}$ & $1363^{+94}_{-93}$ \\
Mass ($M_\odot$) & $0.062^{+0.008}_{-0.015}$ & $0.059^{+0.010}_{-0.015}$  \\
Age (Gyr) & \multicolumn{2}{c}{$1.9^{+2.0}_{-1.0}$} \\
\noalign{\smallskip}
\hline\hline
\end{tabular}
\end{table}

The photometric inputs were the absolute magnitudes of each component in the \YE, \JE\ and \HE\ bands. These were derived from the apparent magnitudes in \Euclid\ DR1 by subtracting the distance modulus corresponding to the trigonometric distance of the system. Their uncertainties are estimated by the quadratic sum of photometric and distance errors.

The model magnitudes were interpolated linearly within each grid in mass and logarithmic age. We adopted uniform priors in mass and age over the full range of each grid, 0.0005--0.08\,M$_\odot$ and 0.002--13\,Gyr for Sonora Diamondback, and 0.0003--1.4\,M$_\odot$ and 0.0005--10\,Gyr for ATMO2020+BHAC15. The likelihood was Gaussian in the three absolute magnitudes, treated as independent, and the posteriors and Bayesian evidences were computed with nested sampling. We first fitted each component independently, and then both components jointly with a common age, as expected for a coeval binary. We adopted the medians of the marginalized posterior distributions as best estimates and the 16th and 84th percentiles as 1$\sigma$ uncertainties.  The nearest node of each grid lies within 0.12$\sigma$ of the posterior medians in mass and age in all fits, confirming that the interpolation reproduces the tabulated models.

The joint fit yields $T_{\rm eff}=1381^{+132}_{-103}$\,K (Sonora Diamondback) and $1437^{+97}_{-98}$\,K (ATMO2020+BHAC15) for the primary, and $1333^{+86}_{-88}$\,K and $1363^{+94}_{-93}$\,K for the secondary. Both model sets agree with each other. The derived masses are $0.059^{+0.009}_{-0.017}$\,M$_\odot$ (Sonora Diamondback) and $0.062^{+0.008}_{-0.015}$\,M$_\odot$ (ATMO2020+BHAC15) for the primary, and $0.055^{+0.011}_{-0.016}$\,M$_\odot$ and $0.059^{+0.010}_{-0.015}$\,M$_\odot$ for the secondary, placing both components in the substellar regime. In the Sonora Diamondback fits the posterior ends at $\approx$75--77\,M$_{\rm Jup}$, below the grid limit of 0.08\,M$_\odot$. In the ATMO2020+BHAC15 fits the posterior also ends at $\approx$78\,M$_{\rm Jup}$ (0.075\,M$_\odot$) above the upper boundary of the ATMO2020 grid (0.075\,M$_\odot$), but does not enter significantly into the stellar domain, corresponding to BHAC15 models. In all cases the highest masses are only reached at older ages: the median age of the samples with $M_{\rm A}>70$\,M$_{\rm Jup}$ is 4.0\,Gyr (ATMO2020+BHAC15) and 5.2\,Gyr (Sonora Diamondback), compared with $\approx$2\,Gyr for the full posterior. The median mass of the primary exceeds the empirical lithium--burning limit  of $51.48^{+0.22}_{-4.00}\,M_{\rm Jup}$, established by \citealp{Martin_2022}, with 72\% (Sonora Diamondback) and 80\% (ATMO2020+BHAC15) of its posterior above it, so lithium is probably depleted. For the secondary the median also exceeds the limit, but only  65\% and 75\% of the posterior lies above it, so its mass alone does not tell whether it has depleted its lithium. Moreover, for such cool types the \ion{Li}{1} line is not expected to be detectable in either case, as lithium is increasingly locked into molecules \citep{Burrows_1999}. The mass ratio, $0.96_{-0.16}^{+0.15}$ (Sonora Diamondback) and $0.97_{-0.09}^{+0.06}$ (ATMO2020+BHAC15), is close to unity, as commonly found in brown dwarf binaries \citep[e.g.][]{burgasser2007, Fontanive2018}. For the system age, the joint fit gives $1.9^{+2.9}_{-1.1}$\,Gyr (Sonora Diamondback) and $1.9^{+2.0}_{-1.0}$\,Gyr (ATMO2020+BHAC15). The results for the joint fit are listed in Table~\ref{tab:RESULTS}. Although the two sets of models agree with each other, we adopt the ATMO2020+BHAC15 values hereafter. Unlike ATMO2020 alone, its mass range extends up to 1.4\,M$_\odot$, so the mass posterior is not truncated by the grid boundary. The independent fits with ATMO2020+BHAC15 yield $2.6^{+3.8}_{-1.6}$\,Gyr and $2.8^{+3.9}_{-1.6}$\,Gyr for the primary and the secondary. Their difference is consistent with zero and the Bayesian evidence is comparable for both scenarios, so we adopt the common--age solution.


\begin{figure}[t!]
    \centering
    \includegraphics[width=0.475\textwidth]{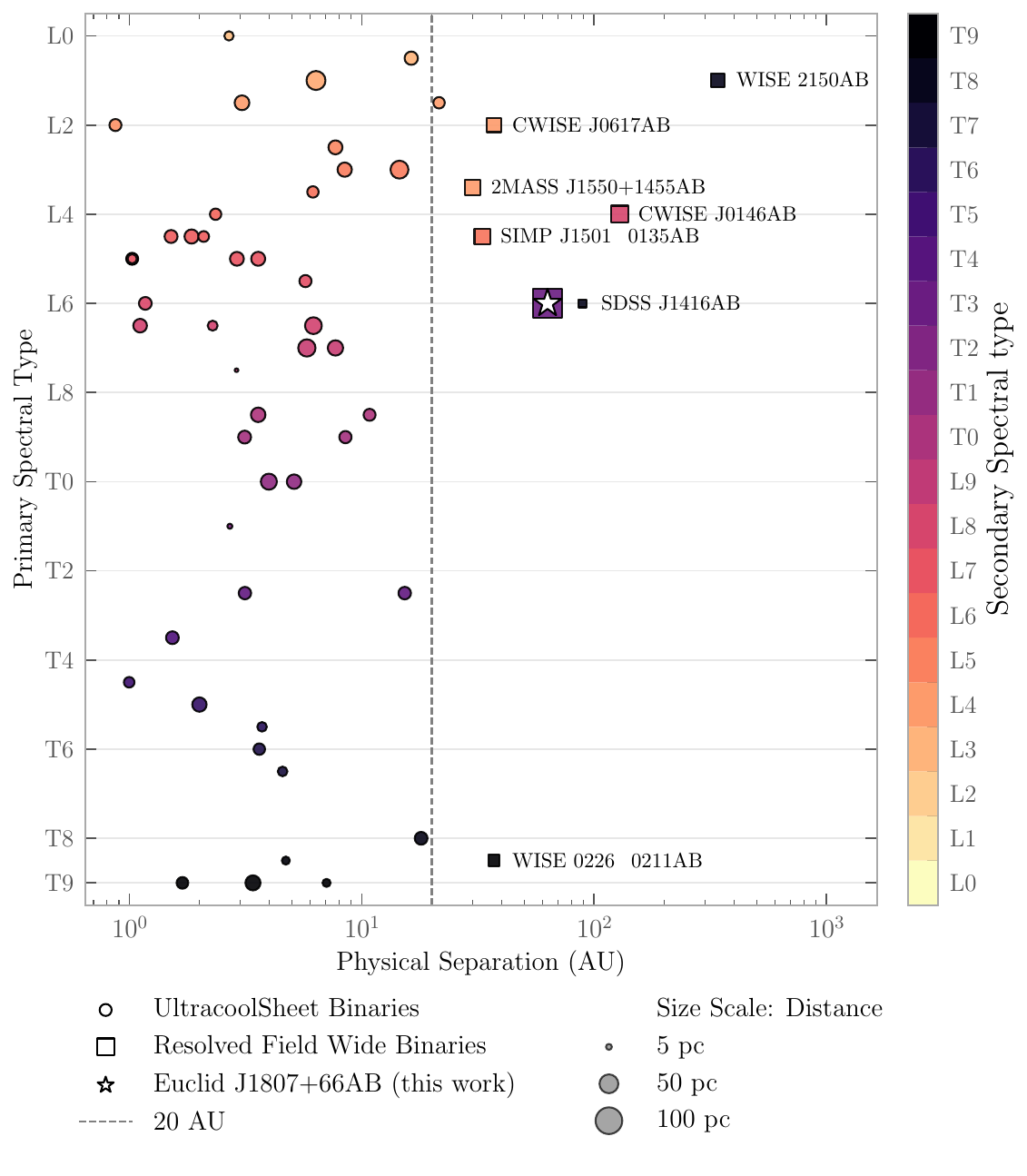}
    \caption{Distribution of physical separation for binary systems as a function of their primary spectral types. Circles represent systems listed in the UltracoolSheet \citep{UltracoolSheet}, squares indicate other wide systems compiled from the literature \citep{Burgasser_2009, Burningham2010,Scholz2010, Artigau_2011, Faherty_2020, Softich_2022, Humphreys_2023}. The binary presented in this work, Euclid\;J1807+66AB, is highlighted with a star symbol. The color scale represents the spectral type of the secondary component. The marker size is proportional to the system distance.}
    \label{fig:spt_vs_sep}
\end{figure}

\begin{table*}
\centering
\caption{Wide ($s\gtrsim20$~AU) resolved binaries known in the field and Euclid\;J1807+66AB.}
\label{tab:wide_binaries}
\begin{tabular}{l  @{\hspace{0.8cm}}  c  @{\hspace{0.8cm}}  c  @{\hspace{0.8cm}}  c  @{\hspace{0.8cm}} c  @{\hspace{0.8cm}}  c}
\hline\hline
\noalign{\smallskip}
System & SpT (primary) & SpT (secondary) & $s$ (AU) & $d$ (pc) & Ref. \\
\noalign{\smallskip}
\hline
\noalign{\smallskip}
CWISE J0146$-$0508AB  & L4   & L8   & $129\pm15$   & $41\pm5^{\rm a}$ & 1 \\
WISEPA J0226$-$0211AB & T8.5 & Y0   & 37           & $17.8\pm0.8^{\rm b}$ & 2 \\
CWISE J0617+1945AB    & L2   & L4   & $37\pm8$     & $28.2\pm5.7^{\rm a}$ & 3 \\
SDSS J1416+1348AB     & L6   & T7.5 & $89.3\pm1.5$ & $9.10\pm0.15^{\rm b}$& 4, 5, 6\\  
SIMP J1501$-$0135AB   & L4.5 & L5.5 & $33\pm6$           & $34\pm6^{\rm a}$   & 7 \\
2MASS J1550+1455AB    & L3.5 & L4   & $30\pm3$           & $33\pm3^{\rm a}$ & 8 \\
WISE 2150$-$7520AB    & L1   & T8   & 341          & $24.18\pm0.16^{\rm b}$   & 9 \\
\noalign{\smallskip}
\hline
\noalign{\smallskip}
Euclid\;J1807+66AB (this work) & L6$_{-2}^{+1}$   & T3$_{-5}^{+1}$     & $63\pm15$     & $119 \pm 28\,^{\rm b}$ & 10 \\
\noalign{\smallskip}
\hline\hline
\end{tabular}
\par\smallskip
\begin{minipage}{0.85\textwidth}
\footnotesize
\textbf{Notes.} $^{\rm a}$ Spectrophotometric distance. $^{\rm b}$ Trigonometric distance.\\
\textbf{References.} (1) \citet{Softich_2022}; (2) \citet{Kirkpatrick_2019}; (3) \citet{Humphreys_2023}; (4) \citet{Burningham2010}; (5) \citet{Scholz2010}; (6) \citet{Dupuy&Liu_2012}; (7) \citet{Artigau_2011}; (8) \citet{Burgasser_2009}; (9) \citet{Faherty_2020}; (10) this work. 
\end{minipage}
\end{table*}

\section{Discussion of the Wide Binary Nature and Formation Constraints} \label{sec: wide discussion}

As previously mentioned, this system constitutes one of the rare examples of wide brown dwarf binaries in the field, joining a small group, listed in Table \ref{tab:wide_binaries}, that includes 2MASS J1550+1455AB \citep{Burgasser_2009}, SIMP J1501--0135AB \citep{Artigau_2011}, SDSS\,J1416+1348AB \citep{Burningham2010,Scholz2010}, WISE 0226--021AB \citep{Kirkpatrick_2019},  WISE\,2150--7520AB \citep{Faherty_2020}, CWISE\,J0146--0508AB \citep{Softich_2022}, and CWISE\,J0617+1945AB \citep{Humphreys_2023}. Fig.\,\ref{fig:spt_vs_sep} illustrates the distribution of binary systems as a function of their primary spectral type and physical separation. As observed, there is a strong statistical tendency for field substellar binaries to favor highly compact orbital configurations, with an observed peak in separation around 4\,AU \citep{burgasser2007}. The majority of these systems have separations below 10\,AU, a finding that is further supported by theoretical models (e.g., \citealp{Bate2002}), which predict that very low-mass (M$_{tot}<0.1\,$M$_{\odot}$) binaries are unlikely to survive until they reach field age. Euclid\;J1807+66AB is slightly above this mass limit. However, it is rare to find field brown dwarf binaries that exceed the 20\,AU threshold.

In this diagram (Fig. \ref{fig:spt_vs_sep}), the mentioned outstanding systems and our new discovery, Euclid\;J1807+66AB, are clearly separated from the typical substellar population. Furthermore, Euclid\;J1807+66AB stands out as one of the systems composed of the coldest spectral types, surpassed in this regard only by SDSS\,J1416+1348AB, which consists of an L6 primary and a late-T secondary, and WISE 0226--0211, that is composed by a T8.5+Y0. Other systems from the UltracoolSheet \citep*{UltracoolSheet} that appear close to these in the parameter space presumably correspond to very-low-mass stars or young systems. While young binaries in star-forming regions can exhibit wide separations, previous studies (e.g. \citealp{Close_2007}) predict that these systems will eventually be disrupted by gravitational interactions before reaching typical field ages, as the probability of random encounters is increased in higher-density environments. Furthermore, \cite{Burgasser_2003} argues that the disruption caused by encounters with stellar and giant molecular clouds, previously described by \cite*{Weinberg_Shapiro_Wasserman_1987},  is not feasible, as such encounters would not occur frequently enough; instead, they propose that the dissolution of these wide systems must take place earlier in the formation process.

Indeed, Euclid\;J1807+66AB deviates from empirical predictions regarding the maximum stable separations for such systems. \cite{Burgasser_2003}  established that the maximum separation of substellar binary systems  is proportional to their total mass, i.e., $\propto M_{tot}^2$, which provides an upper separation limit of approximately 20.5\,AU for this system. Furthermore, \cite{Close_2003} proposed that the stability of field binaries is fundamentally contingent upon their binding energy, stipulating that only systems with binding energies $\ge 10^{42.5}$\,erg can survive. With an estimated binding energy of approximately $10^{42}$\,erg, Euclid\;J1807+66AB falls below this stability threshold and demonstrates that Euclid\;J1807+66AB does not align with either of the empirical scaling relations. The survival of the system is most likely attributable to its formation within a low--density environment.  

The system is consistent with theoretical frameworks based on cloud fragmentation. \cite{Zuckerman&Song2009} established a theoretical lower binding energy limit of $\ge 10^{40.5}$\,erg derived from the fragmentation hypothesis. The survival and structural properties of Euclid\;J1807+66AB therefore provide evidence in support of the hypothesis that this wide binary formed via the fragmentation of a protostellar cloud more massive than the minimum Jeans mass \citep{Low&Lynden-Bell1976}.

Finally, it should be noted that the size of the markers in Fig. \ref{fig:spt_vs_sep} is proportional to the distance to the system. This visual representation reveals that the wide binary discovered in this work is the most distant field wide brown dwarf binary identified to date. This fact demonstrates the extraordinary depth and spatial resolution capabilities of the \Euclid\ Space Telescope, thus establishing a solid precedent for the future detection and characterization of resolved brown dwarf binary systems, even at large distances.


\section{CONCLUSIONS}\label{sec:conclusions} 

We present the discovery and characterization of Euclid\;J1807+66AB, a wide ultracool binary detected in \Euclid\ data and followed up spectroscopically with EMIR and OSIRIS+. The primary is a late--L dwarf and the secondary lies within the L/T transition. Fitting the blended spectra with synthetic binary templates yields spectral types of L6$_{-2}^{+1}$ for the primary and T3$_{-5}^{+1}$ for the secondary, in agreement with their position in the \Euclid\ color--color diagrams. The spectra show FeH, CrH, H$_2$O, CH$_4$ (revealing the secondary), \ion{Na}{1} and \ion{K}{1} lines, and the CO bandhead, while \ion{Li}{1} is not detected at the spectral resolution (pEW $\lesssim5$~\AA).

The \Euclid\ astrometry gives a parallax of $8.4\pm2.0$~mas, i.e.\ a distance of $119 \pm 28$~pc, consistent with the spectrophotometric distances of the two components. The proper motions and parallaxes of the two components are consistent with each other, which supports their physical association. The angular separation of $0\farcs527\pm0\farcs002$ corresponds to a projected separation of $63\pm15$~AU.

The ATMO2020+BHAC15 models yield $T_{\rm eff}=1437^{+97}_{-98}$ and $1363^{+94}_{-93}$~K and masses of $0.062^{+0.008}_{-0.015}\,M_\odot$ and $0.059^{+0.010}_{-0.015}\,M_\odot$ ($q=0.97^{+0.06}_{-0.09}$) for the primary and the secondary, respectively. The independent ages of the two components are consistent with each other, and the joint fit gives a common age of $1.9^{+2.0}_{-1.0}$~Gyr. The Sonora Diamondback models give consistent results.

Euclid\;J1807+66AB is an outlier among field brown dwarf binaries. While the vast majority of substellar multiple systems exhibit a distribution strongly concentrated in highly compact orbits, Euclid\;J1807+66AB features a projected physical separation three times the $\sim$20~AU beyond which such binaries are rare. Its binding energy, $\approx10^{42}$~erg, lies below the threshold of \citet{Close_2003} but above the lower limit of \citet{Zuckerman&Song2009}, so the system is consistent with formation by cloud fragmentation and survival to field ages. It is also the most distant field wide brown dwarf binary identified to date, which illustrates the spatial resolution of \Euclid\ for detecting and characterizing such systems. Future \Euclid\ epochs will tighten the parallax and distance, and further wide binaries are expected to be found in the \Euclid\ data.


\begin{acknowledgments}

Funding for SMT,  CDT, ELM, MŽ, NV, NS, ST, KB and JYZ was provided by the European Union (ERC AdG SUBSTELLAR, GA 101054354). VB, NL support from the Agencia Estatal de Investigación del Ministerio de Ciencia e Innovación (AEI-MCINN) under grants PID2022-137241NB-C41 the PID2025-176415NB-I00\@ and PID2025-169716NB-C33. JYZ acknowledges the support from the Western Postdoctoral Fellowship provided by Western University. This work is part of grant CEX2025-001609-S, awarded to the Instituto de Astrofísica de Canarias under the Severo Ochoa Centre of Excellence program and funded by MICIU/AEI/10.13039/501100011033. This work has made use of the \Euclid\ DR1 data from the \Euclid\ mission of the European Space Agency (ESA), 2026, \href{https://esdcdoi.esac.esa.int/doi/html/data/astronomy/euclid/edr1.html}{https://doi.org/10.57780/esa-d079c51}. This work has made use of the \Euclid\ Q1 data from the \Euclid\ mission of the European Space Agency (ESA), 2025, \href{https://doi.org/10.57780/esa-2853f3b}{https://doi.org/10.57780/esa-2853f3b}. This research makes use of ESA Datalabs (\href{https://datalabs.esa.int}{datalabs.esa.int}), an initiative by ESA's Data Science and Archives Division in the Science and Operations Department, Directorate of Science. Based on observations made with the Gran Telescopio Canarias (GTC), in the Spanish Observatorio del Roque de los Muchachos of the Instituto de Astrofísica de Canarias, under the programme GTCMULTIPLE2D-25A. This research has benefitted from the SpeX Prism Spectral Libraries, maintained by Adam Burgasser at \href{http://www.browndwarfs.org/spexprism}{http://www.browndwarfs.org/spexprism}. This work has benefited from The UltracoolSheet at \href{http://bit.ly/UltracoolSheet}{http://bit.ly/UltracoolSheet}, maintained by Will Best, Trent Dupuy, Michael Liu, Aniket Sanghi, Rob Siverd, and Zhoujian Zhang. We would like to thank Isabelle Baraffe for providing us with the ATMO2020 models adapted to \Euclid's magnitudes. This research has made use of the Astrophysics Data System, funded by NASA under Cooperative Agreement 80NSSC25M7105. This research has made use of the SIMBAD database, the VizieR catalog access tool, and the Aladin sky atlas, operated at CDS, Strasbourg, France. The authors declare the use of generative AI (Claude Sonnet 5.5) as an auxiliary tool in the coding and writing process.

\end{acknowledgments}


\facilities{\textit{Euclid space mission, GTC (EMIR and OSIRIS)}}

\software{
PyEmir \citep{Pyemir}, 
IRAF \citep{Tody1986}, 
PypeIt \citep{Prochaska2020}, 
Astropy \citep{2013A&A...558A..33A,2018AJ....156..123A,2022ApJ...935..167A},
Matplotlib \citep{matplotlib}, 
SciPy \citep{2020SciPy-NMeth}, 
UltraNest \citep{Buchner2021}}.

\appendix
\section{Physical Properties Corner Plots}

\begin{figure*}[h!]
    \centering
    \includegraphics[width=0.57\textwidth]{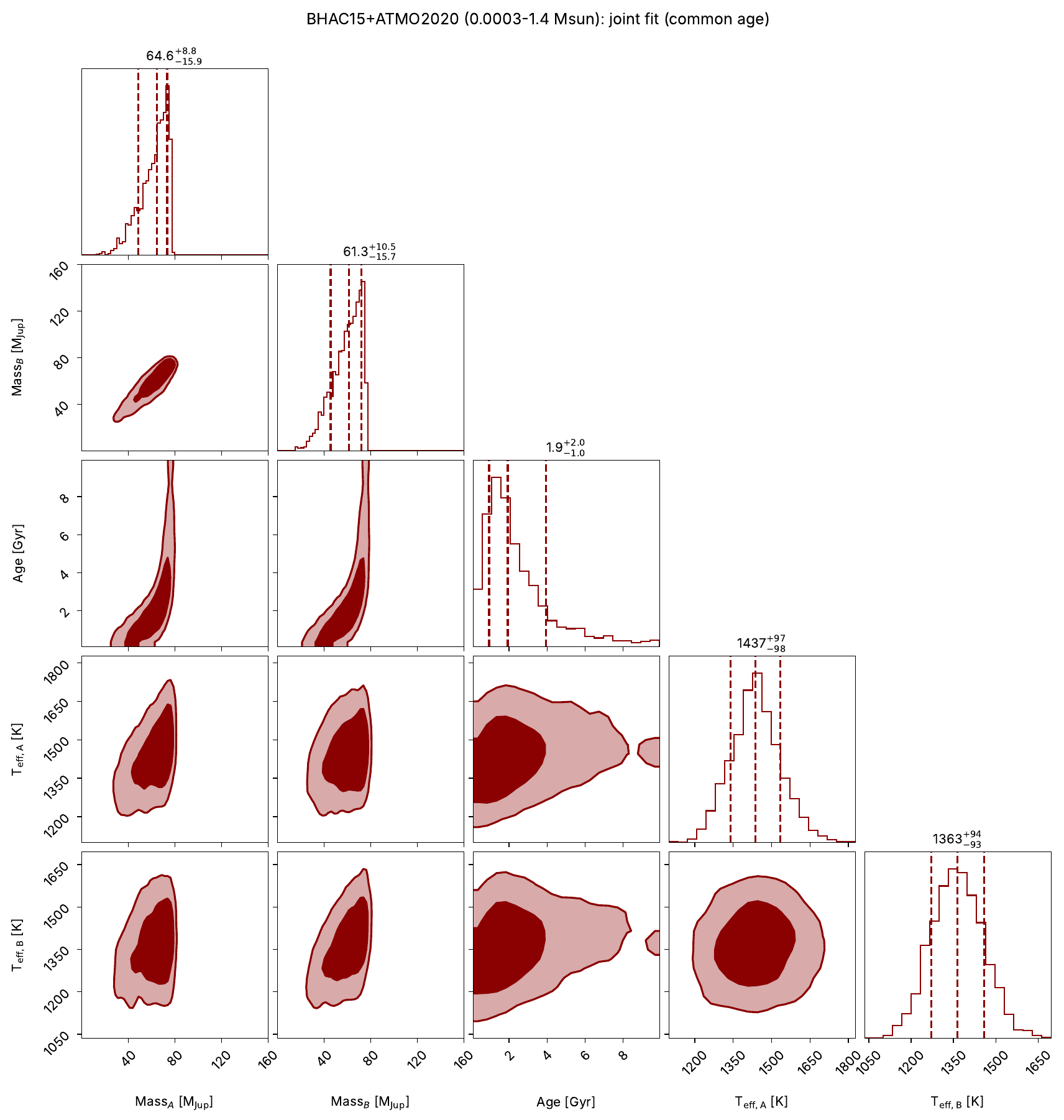}
    \caption{Posterior distributions of the joint fit (common age) of Euclid\;J1807+66A and Euclid\;J1807+66B with the ATMO2020+BHAC15 models. Diagonal panels: marginalized distributions of the masses, age and $T_{\rm eff}$, with the median and the 16th--84th percentiles (dashed lines and panel titles). Contours enclose 68\% and 95\% of the posterior.}
    \label{fig:corner_joint}
\end{figure*}

\begin{figure*}[h]
    \centering
    \includegraphics[width=0.52\textwidth]{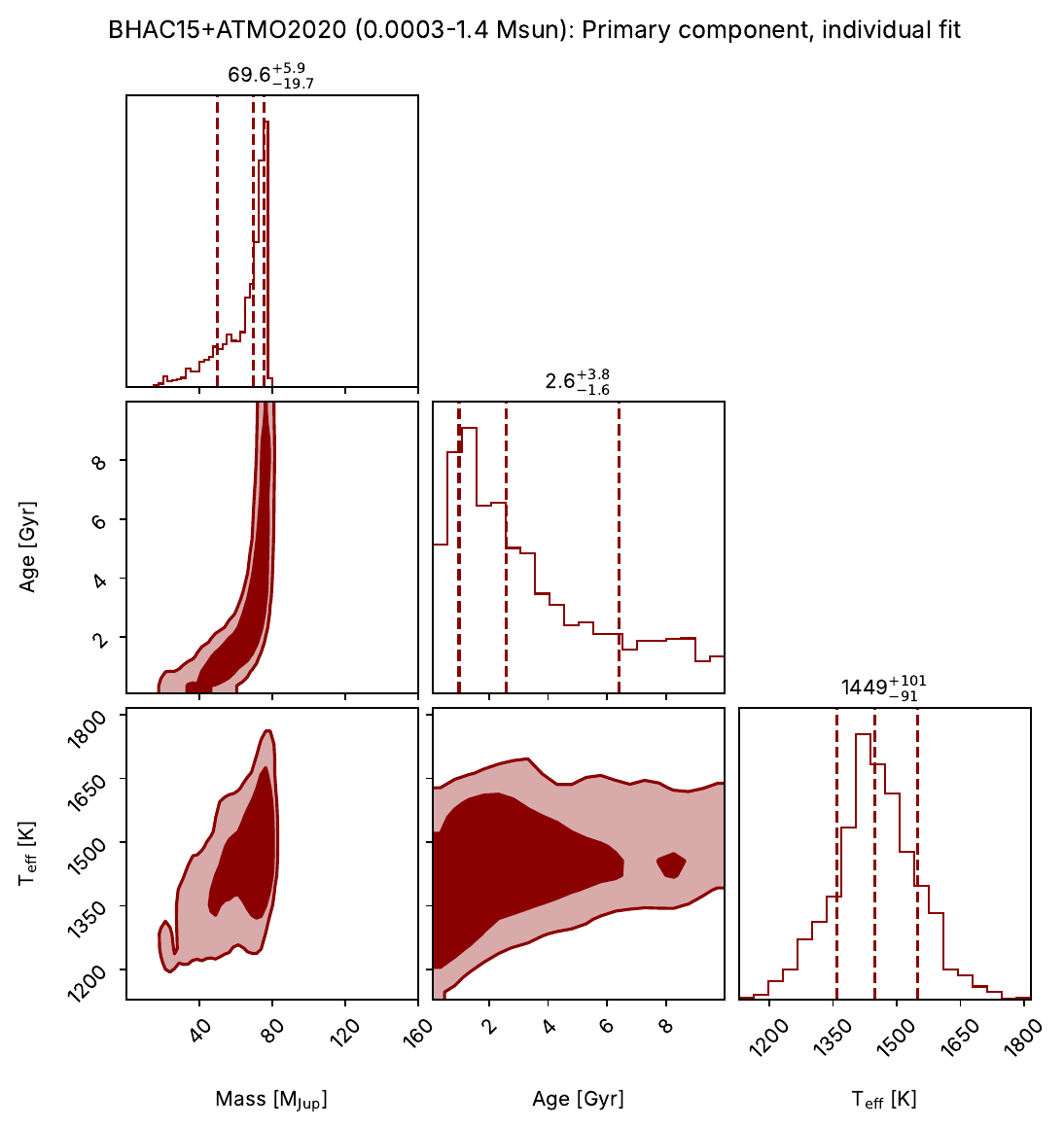}
    \caption{Same as Fig.~\ref{fig:corner_joint}, for the independent fit of Euclid\;J1807+66A with the ATMO2020+BHAC15 models.}
\end{figure*}

\begin{figure*}[h]
    \centering
    \includegraphics[width=0.52\textwidth]{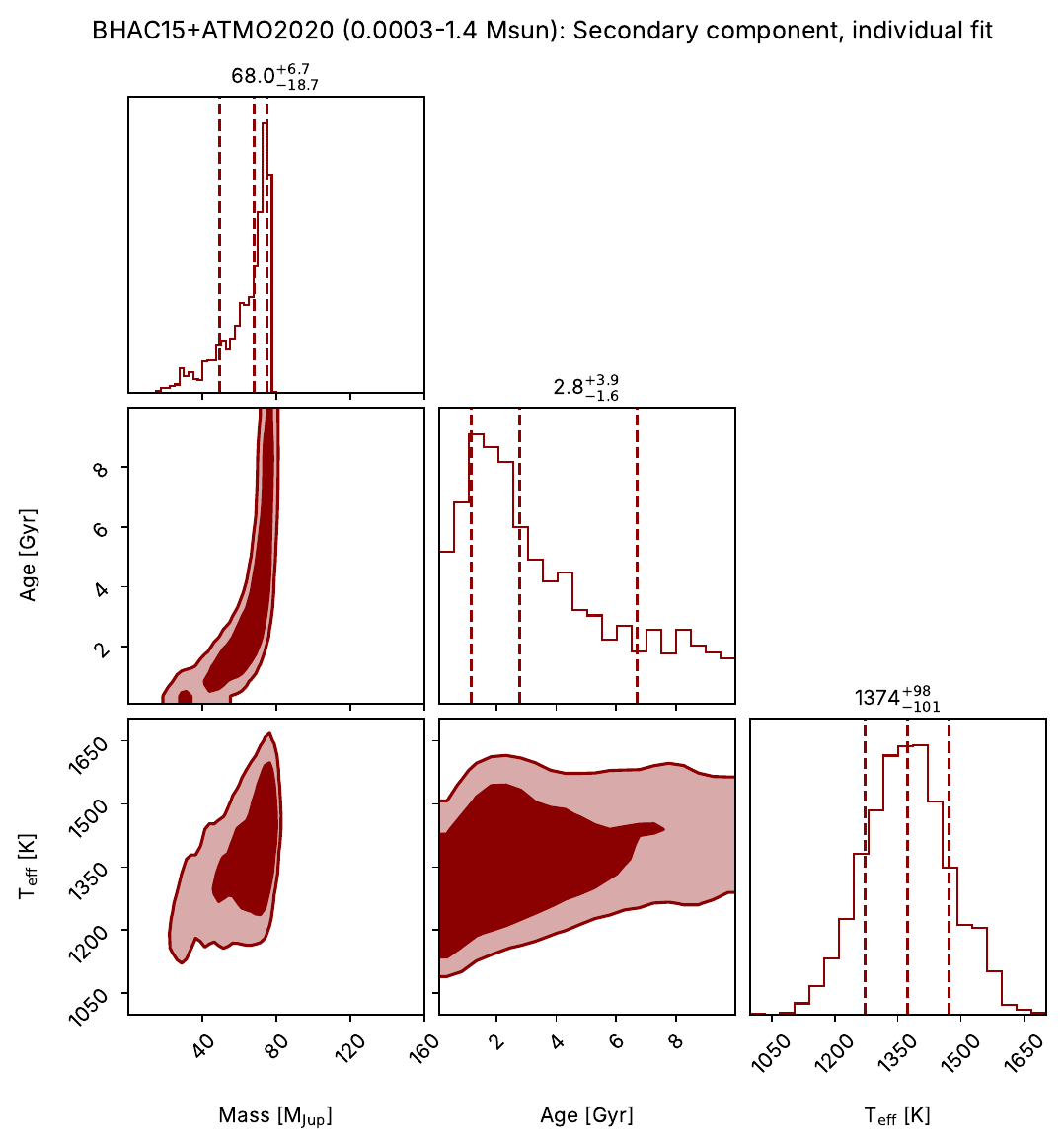}
    \caption{Same as Fig.~\ref{fig:corner_joint}, for the independent fit of Euclid\;J1807+66B with the ATMO2020+BHAC15 models.}
\end{figure*}

\begin{figure*}[h]
    \centering
    \includegraphics[width=0.57\textwidth]{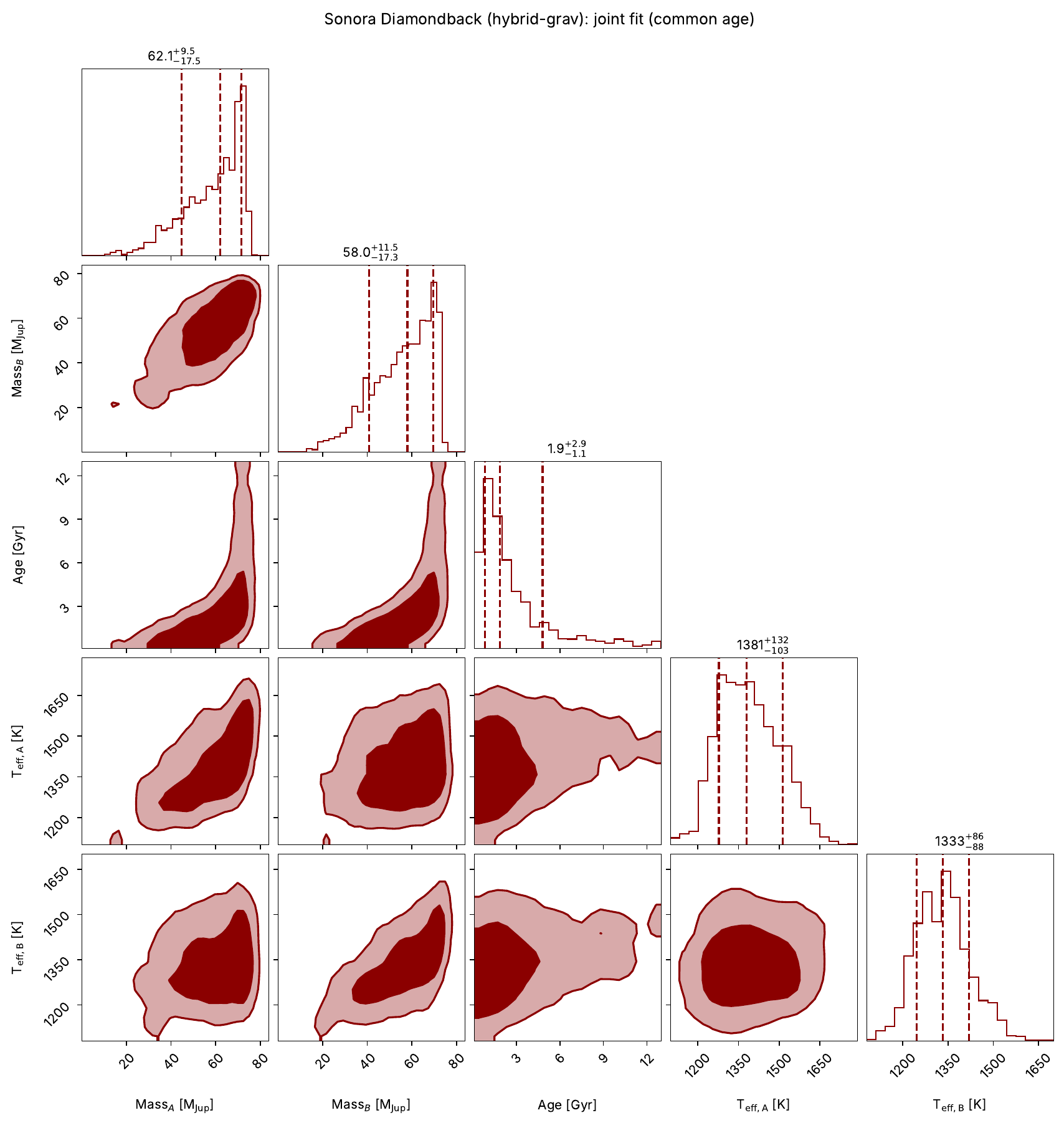}
    \caption{Same as Fig.~\ref{fig:corner_joint}, for the joint fit with the Sonora Diamondback models.}
\end{figure*}

\bibliography{sample701}{}

@ARTICLE{2022ApJ...935..167A,
       author = {{Astropy Collaboration} and {Price-Whelan}, Adrian M. and {Lim}, Pey Lian and {Earl}, Nicholas and others},
        title = "{The Astropy Project: Sustaining and Growing a Community-oriented Open-source Project and the Latest Major Release (v5.0) of the Core Package}",
      journal = {\apj},
         year = 2022,
        month = aug,
       volume = {935},
       number = {2},
          eid = {167},
        pages = {167},
          doi = {10.3847/1538-4357/ac7c74},
archivePrefix = {arXiv},
       eprint = {2206.14220},
 primaryClass = {astro-ph.IM},
       adsurl = {https://ui.adsabs.harvard.edu/abs/2022ApJ...935..167A}
}

@ARTICLE{2018AJ....156..123A,
       author = {{Astropy Collaboration} and {Price-Whelan}, A.~M. and {Sip{\H{o}}cz}, B.~M. and {G{\"u}nther}, H.~M. and others},
        title = "{The Astropy Project: Building an Open-science Project and Status of the v2.0 Core Package}",
      journal = {\aj},
         year = 2018,
        month = sep,
       volume = {156},
       number = {3},
          eid = {123},
        pages = {123},
          doi = {10.3847/1538-3881/aabc4f},
archivePrefix = {arXiv},
       eprint = {1801.02634},
 primaryClass = {astro-ph.IM},
       adsurl = {https://ui.adsabs.harvard.edu/abs/2018AJ....156..123A}
}

@ARTICLE{2013A&A...558A..33A,
       author = {{Astropy Collaboration} and {Robitaille}, Thomas P. and {Tollerud}, Erik J. and {Greenfield}, Perry and others},
        title = "{Astropy: A community Python package for astronomy}",
      journal = {\aap},
         year = "2013",
        month = "Oct",
       volume = {558},
          eid = {A33},
        pages = {A33},
          doi = {10.1051/0004-6361/201322068},
archivePrefix = {arXiv},
       eprint = {1307.6212},
 primaryClass = {astro-ph.IM},
       adsurl = {https://ui.adsabs.harvard.edu/abs/2013A&A...558A..33A}
}

@article{Buchner2021, doi = {10.21105/joss.03001}, url = {https://doi.org/10.21105/joss.03001}, year = {2021}, publisher = {The Open Journal}, volume = {6}, number = {60}, pages = {3001}, author = {Buchner, Johannes}, title = {UltraNest - a robust, general purpose Bayesian inference engine}, journal = {Journal of Open Source Software} }

@ARTICLE{2020SciPy-NMeth,
  author  = {Virtanen, Pauli and Gommers, Ralf and Oliphant, Travis E. and
            Haberland, Matt and Reddy, Tyler and Cournapeau, David and
            Burovski, Evgeni and Peterson, Pearu and Weckesser, Warren and
            Bright, Jonathan and {van der Walt}, St{\'e}fan J. and
            Brett, Matthew and Wilson, Joshua and Millman, K. Jarrod and
            Mayorov, Nikolay and Nelson, Andrew R. J. and Jones, Eric and
            Kern, Robert and Larson, Eric and Carey, C J and
            Polat, {\.I}lhan and Feng, Yu and Moore, Eric W. and
            {VanderPlas}, Jake and Laxalde, Denis and Perktold, Josef and
            Cimrman, Robert and Henriksen, Ian and Quintero, E. A. and
            Harris, Charles R. and Archibald, Anne M. and
            Ribeiro, Ant{\^o}nio H. and Pedregosa, Fabian and
            {van Mulbregt}, Paul and {SciPy 1.0 Contributors}},
  title   = {{{SciPy} 1.0: Fundamental Algorithms for Scientific
            Computing in Python}},
  journal = {Nature Methods},
  year    = {2020},
  volume  = {17},
  pages   = {261--272},
  adsurl  = {https://rdcu.be/b08Wh},
  doi     = {10.1038/s41592-019-0686-2},
}

@Article{matplotlib,
  Author    = {Hunter, J. D.},
  Title     = {Matplotlib: A 2D graphics environment},
  Journal   = {Computing in Science \& Engineering},
  Volume    = {9},
  Number    = {3},
  Pages     = {90--95},
  publisher = {IEEE COMPUTER SOC},
  doi       = {10.1109/MCSE.2007.55},
  year      = 2007
}

@article{Euclid_overview,
	author = {{Euclid Collaboration: Y. Mellier} and others},
	title = {Euclid - I. Overview of the Euclid mission★},
	DOI= "10.1051/0004-6361/202450810",
	url= "https://doi.org/10.1051/0004-6361/202450810",
	journal = {A\&A},
	year = 2025,
	volume = 697,
	pages = "A1",
}

@article{Q1-TP001,
	author = {{Euclid Collaboration: H. Aussel} and {Tereno}, I. and {Schirmer}, M. and others},
	title = {Euclid Quick Data Release (Q1) - I. Data release overview},
	DOI= "10.1051/0004-6361/202554610",
	url= "https://doi.org/10.1051/0004-6361/202554610",
	journal = {A\&A},
	year = 2026,
	volume = 711,
	pages = "A1",
}

@ARTICLE{Q1-TP003,
     author = {{Euclid Collaboration: G. Polenta} and {Frailis}, M. and {Alavi}, A. and others},
       title = "{Euclid Quick Data Release (Q1). III. NIR processing and data products}",
      journal = {\aap},
         year = 2026,
        month = jun,
       volume = {711},
          eid = {A3},
        pages = {A3},
          doi = {10.1051/0004-6361/202554657},
       adsurl = {https://ui.adsabs.harvard.edu/abs/2026A&A...711A...3E}
}

@ARTICLE{EuclidSkyVIS,
author = {{Euclid Collaboration: M. Cropper} and {Al-Bahlawan}, A. and {Amiaux}, J. and others},
	title = {Euclid - II. The VIS instrument},
	DOI= "10.1051/0004-6361/202450996",
	url= "https://doi.org/10.1051/0004-6361/202450996",
	journal = {A\&A},
	year = 2025,
	volume = 697,
	pages = "A2",
}

@article{Schirmer-EP18,
       author = {{Euclid Collaboration: M. Schirmer} and {Jahnke}, K. and {Seidel}, G. and others},
        title = "{Euclid preparation. XVIII. The NISP photometric system}",
      journal = {\aap},
         year = 2022,
        month = jun,
       volume = {662},
          eid = {A92},
        pages = {A92},
          doi = {10.1051/0004-6361/202142897},
archivePrefix = {arXiv},
       eprint = {2203.01650},
 primaryClass = {astro-ph.IM},
       adsurl = {https://ui.adsabs.harvard.edu/abs/2022A&A...662A..92E}
}

@article{EuclidCol_Gillard,
	author = {{Euclid Collaboration: W. Gillard}  and {Maciaszek, T.} and {Prieto, E.} and {Grupp, F.} and {Costille, A.} and {Jahnke, K.} and {Clemens, J.} and {Dusini, S.} and {Carle, M.} and {Sirignano, C.} and {Medinaceli, E.} and {Ligori, S.} and {Franceschi, E.} and {Trifoglio, M.} and {Bon, W.} and {Barbier, R.} and {Ferriol, S.} and {Secroun, A.} and {Auricchio, N.} and {Battaglia, P.} and {Bonoli, C.} and {Corcione, L.} and {Hormuth, F.} and {Le Mignant, D.} and {Morgante, G.} and {Padilla, C.} and {Toledo-Moreo, R.} and {Valenziano, L.} and {Bender, R.} and {Castander, F. J.} and {Lilje, P. B.} and {Balestra, A.} and {Barriere, J.-J. C.} and {Berthe, M.} and {others}},
	title = {Euclid preparation - LXXVII. The NISP spectroscopy channel: Ground performance and calibration},
	DOI= "10.1051/0004-6361/202555859",
	url= "https://doi.org/10.1051/0004-6361/202555859",
	journal = {A\&A},
	year = 2026,
	volume = 707,
	pages = "A227",
}

@ARTICLE{Basri1999AJ....118.2460B,
      author = {{Basri}, Gibor and {Mart{\'\i}n}, Eduardo L.},
       title = "{PPL 15: The First Brown Dwarf Spectroscopic Binary}",
     journal = {\aj},
        year = 1999,
       month = nov,
      volume = {118},
      number = {5},
       pages = {2460-2465},
         doi = {10.1086/301079},
archivePrefix = {arXiv},
      eprint = {astro-ph/9908015},
primaryClass = {astro-ph},
      adsurl = {https://ui.adsabs.harvard.edu/abs/1999AJ....118.2460B}
}

@ARTICLE{Martin1999Sci...283.1718M,
      author = {{Martín}, E.~L. and {Brandner}, W. and {Basri}, G.},
       title = "{A Search for Companions to Nearby Brown Dwarfs: The Binary DENIS-P J1228.2-1547}",
     journal = {Science},
        year = 1999,
       month = mar,
      volume = {283},
       pages = {1718},
         doi = {10.1126/science.283.5408.1718},
      adsurl = {https://ui.adsabs.harvard.edu/abs/1999Sci...283.1718M}
}

@article{Martin_1999,
doi = {10.1086/301107},
url = {https://doi.org/10.1086/301107},
year = {1999},
month = {nov},
publisher = {},
volume = {118},
number = {5},
pages = {2466},
author = {{Martín}, E.~L.  and Delfosse, Xavier and Basri, Gibor and Goldman, Bertrand and Forveille, Thierry and Osorio, Maria Rosa Zapatero},
title = {Spectroscopic Classification of Late-M and L
Field Dwarfs},
journal = {The Astronomical Journal}
}

@ARTICLE{Martin2000,
       author = {{Mart{\'\i}n}, E.~L. and {Brandner}, W. and {Bouvier}, J. and {Luhman}, K.~L. and {Stauffer}, J. and {Basri}, G. and {Zapatero Osorio}, M.~R. and {Barrado y Navascu{\'e}s}, D.},
        title = "{Membership and Multiplicity among Very Low Mass Stars and Brown Dwarfs in the Pleiades Cluster}",
      journal = {\apj},
         year = 2000,
        month = nov,
       volume = {543},
       number = {1},
        pages = {299-312},
          doi = {10.1086/317089},
archivePrefix = {arXiv},
       eprint = {astro-ph/0004174},
 primaryClass = {astro-ph},
       adsurl = {https://scixplorer.org/abs/2000ApJ...543..299M}
}

@ARTICLE{Martin2003ApJ...594..525M,
      author = {{Mart{\'\i}n}, Eduardo L. and {Barrado y Navascu{\'e}s}, David and {Baraffe}, Isabelle and {Bouy}, Herv{\'e} and {Dahm}, Scott},
       title = "{A Hubble Space Telescope Wide Field Planetary Camera 2 Survey for Brown Dwarf Binaries in the {\ensuremath{\alpha}} Persei and Pleiades Open Clusters}",
     journal = {\apj},
        year = 2003,
       month = sep,
      volume = {594},
      number = {1},
       pages = {525-532},
         doi = {10.1086/376938},
archivePrefix = {arXiv},
      eprint = {astro-ph/0305316},
primaryClass = {astro-ph},
      adsurl = {https://ui.adsabs.harvard.edu/abs/2003ApJ...594..525M}
}

@ARTICLE{Bouy2003AJ....126.1526B,
      author = {{Bouy}, Herv{\'e} and {Brandner}, Wolfgang and {Mart{\'\i}n}, Eduardo L. and {Delfosse}, Xavier and {Allard}, France and {Basri}, Gibor},
       title = "{Multiplicity of Nearby Free-Floating Ultracool Dwarfs: A Hubble Space Telescope WFPC2 Search for Companions}",
     journal = {\aj},
        year = 2003,
       month = sep,
      volume = {126},
      number = {3},
       pages = {1526-1554},
         doi = {10.1086/377343},
archivePrefix = {arXiv},
      eprint = {astro-ph/0305484},
primaryClass = {astro-ph},
      adsurl = {https://ui.adsabs.harvard.edu/abs/2003AJ....126.1526B}
}

@article{Dominguez-Tagle_2025,
doi = {10.3847/1538-4357/adf72d},
url = {https://doi.org/10.3847/1538-4357/adf72d},
year = {2025},
month = {sep},
publisher = {The American Astronomical Society},
volume = {991},
number = {1},
pages = {84},
author = {Dominguez-Tagle, C. and Žerjal, M. and Sedighi, N. and Mas-Buitrago, P. and Martin, E. L. and Zhang, J.-Y. and Vitas, N. and Béjar, V. J. S. and Tsilia, S. and Muñoz Torres, S. and Lodieu, N. and Barrado, D. and Solano, E. and Cruz, P. and Tata, R. and Phan-Bao, N. and Burgasser, A.},
title = {Euclid Quick Data Release (Q1)—Spectroscopic Search, Classification, and Analysis of Ultracool Dwarfs in the Deep Fields},
journal = {The Astrophysical Journal},
}

@misc{domiguez_tagleDR1,
      title={ApJ, submitted}, 
      author={C. Dominguez-Tagle and S. {Muñoz Torres} and N. Sedighi and M. Žerjal and S. Tsilia and P. Mas-Buitrago and E. L. Martín and V. J. S. Béjar and N. Lodieu and K. Barkaoui and L Rodríguez-Torres and A. Burgasser},
      year={2026},
      eprint={2611.35138},
      archivePrefix={arXiv},
      primaryClass={astro-ph.SR},
      url={https://arxiv.org/abs/2611.35138}, 
}

@inproceedings{cepa2000osiris,
  author    = {Cepa, Jordi and Aguiar-Gonzalez, Marta and Escalera, M. and Gonz{\'a}lez-Serrano, J. Ignacio and Joven-{\'A}lvarez, Enrique and Peraza, L. and Rasilla, Jose L. and Rodr{\'\i}guez-Ramos, Luis F. and Benito, G. and Gonz{\'a}lez, R. and others},
  title     = {{OSIRIS tunable imager and spectrograph}},
  booktitle = {Optical and IR Telescope Instrumentation and Detectors},
  volume    = {4008},
  pages     = {623--631},
  year      = {2000},
  organization = {International Society for Optics and Photonics},
  publisher = {SPIE},
  doi       = {10.1117/12.395435},
  adsurl    = {https://harvard.edu}
}

@article{ZerjalQ1,
	author = {Žerjal, M. and {Dominguez-Tagle, C.} and {Vitas, N.} and {Sedighi, N.} and {Martín, E. L.} and {Zapatero Osorio, M. R.} and {Olivares, J.} and {Muñoz Torres, S.} and {Tsilia, S.} and {Zhang, J.-Y.} and {Barrado, D.} and {Béjar, V. J. S.} and {Bouy, H.} and {Burgasser, A.} and {Cruz, P.} and {Lodieu, N.} and {Mas Buitrago, P.} and {Phan-Bao, N.} and {Solano, E.} and {Tata, R.} and {Goldman, B.} and {Mohandasan, A.} and {Reylé, C.} and {Smart, R. L.} and {Aghanim, N.} and {Altieri, B.} and {Amara, A.} and {Andreon, S.} and {Auricchio, N.} and {Baccigalupi, C.} and {Baldi, M.} and {Balestra, A.} and {Bardelli, S.} and {Battaglia, P.} and {Biviano, A.} and {Bonchi, A.} and {Branchini, E.} and {Brescia, M.} and {Brinchmann, J.} and {Camera, S.} and {Cañas-Herrera, G.} and {Capobianco, V.} and {Carbone, C.} and {Carretero, J.} and {Casas, S.} and {Castellano, M.} and {Castignani, G.} and {Cavuoti, S.} and {Chambers, K. C.} and {Cimatti, A.} and {Colodro-Conde, C.} and {Congedo, G.} and {Conselice, C. J.} and {Conversi, L.} and {Copin, Y.} and {Courbin, F.} and {Courtois, H. M.} and {Cropper, M.} and {Cuby, J.-G.} and {Da Silva, A.} and {Degaudenzi, H.} and {De Lucia, G.} and {Dolding, C.} and {Dole, H.} and {Douspis, M.} and {Dubath, F.} and {Dupac, X.} and {Dusini, S.} and {Escoffier, S.} and {Farina, M.} and {Faustini, F.} and {Ferriol, S.} and {Fotopoulou, S.} and {Frailis, M.} and {Franceschi, E.} and {Galeotta, S.} and {George, K.} and {Gillis, B.} and {Giocoli, C.} and {Gómez-Alvarez, P.} and {Gracia-Carpio, J.} and {Granett, B. R.} and {Grazian, A.} and {Grupp, F.} and {Haugan, S. V. H.} and {Hoar, J.} and {Holmes, W.} and {Hormuth, F.} and {Hornstrup, A.} and {Jahnke, K.} and {Jhabvala, M.} and {Keihänen, E.} and {Kermiche, S.} and {Kiessling, A.} and {Kubik, B.} and {Kuijken, K.} and {Kümmel, M.} and {Kunz, M.} and {Kurki-Suonio, H.} and {Le Boulc’h, Q.} and {Le Brun, A. M. C.} and {Ligori, S.} and {Lilje, P. B.} and {Lindholm, V.} and {Lloro, I.} and {Mainetti, G.} and {Maino, D.} and {Maiorano, E.} and {Mansutti, O.} and {Marggraf, O.} and {Martinelli, M.} and {Martinet, N.} and {Marulli, F.} and {Massey, R.} and {Medinaceli, E.} and {Mei, S.} and {Mellier, Y.} and {Meneghetti, M.} and {Merlin, E.} and {Meylan, G.} and {Mora, A.} and {Moresco, M.} and {Moscardini, L.} and {Nakajima, R.} and {Neissner, C.} and {Niemi, S.-M.} and {Padilla, C.} and {Paltani, S.} and {Pasian, F.} and {Pedersen, K.} and {Percival, W. J.} and {Pettorino, V.} and {Pires, S.} and {Polenta, G.} and {Poncet, M.} and {Popa, L. A.} and {Pozzetti, L.} and {Raison, F.} and {Rebolo, R.} and {Renzi, A.} and {Rhodes, J.} and {Riccio, G.} and {Romelli, E.} and {Roncarelli, M.} and {Saglia, R.} and {Sakr, Z.} and {Sapone, D.} and {Sartoris, B.} and {Schewtschenko, J. A.} and {Schirmer, M.} and {Schneider, P.} and {Secroun, A.} and {Seidel, G.} and {Seiffert, M.} and {Serrano, S.} and {Simon, P.} and {Sirignano, C.} and {Sirri, G.} and {Stanco, L.} and {Steinwagner, J.} and {Tallada-Crespí, P.} and {Taylor, A. N.} and {Tereno, I.} and {Toft, S.} and {Toledo-Moreo, R.} and {Torradeflot, F.} and {Tsyganov, A.} and {Tutusaus, I.} and {Valenziano, L.} and {Valiviita, J.} and {Vassallo, T.} and {Verdoes Kleijn, G.} and {Veropalumbo, A.} and {Wang, Y.} and {Weller, J.} and {Zacchei, A.} and {Zamorani, G.} and {Zerbi, F. M.} and {Zucca, E.} and {Martín-Fleitas, J.} and {Scottez, V.}},
	title = {Euclid: Quick Data Release (Q1) – A photometric search for ultracool dwarfs in the Euclid Deep Fields★},
	DOI= "10.1051/0004-6361/202556980",
	url= "https://doi.org/10.1051/0004-6361/202556980",
	journal = {A\&A},
	year = 2026,
	volume = 711,
	pages = "A37",
}

@article{Pickles_1998,
doi = {10.1086/316197},
url = {https://doi.org/10.1086/316197},
year = {1998},
month = {jul},
publisher = {The University of Chicago Press},
volume = {110},
number = {749},
pages = {863},
author = {Pickles, A. J.},
title = {A Stellar Spectral Flux Library: 1150–25000 Å},
journal = {Publications of the Astronomical Society of the Pacific}
}

@article{EMIR_Garzon_2022,
	author = {Garz\'on, F. and {Balcells, M.} and {Gallego, J.} and {Gry, C.} and {Guzm\'an, R.} and {Hammersley, P.} and {Herrero, A.} and {Mu\~noz-Tu\~n\'on, C.} and {Pell\'o, R.} and {Prieto, M.} and {Bourrec, \'E.} and {Cabello, C.} and {Cardiel, N.} and {Gonz\'alez-Fern\'andez, C.} and {Laporte, N.} and {Milliard, B.} and {Pascual, S.} and {Patrick, L. R.} and {Patr\'on, J.} and {Ram\'{\i}rez-Alegr\'{\i}a, S.} and {Streblyanska, A.}},
	title = {EMIR, the near-infrared camera and multi-object spectrograph for the GTC - EMIR at GTC},
	DOI= "10.1051/0004-6361/202244729",
	url= "https://doi.org/10.1051/0004-6361/202244729",
	journal = {A\&A},
	year = 2022,
	volume = 667,
	pages = "A107",
}

@article{Sanghi_2024,
doi = {10.3847/2515-5172/ad4cec},
url = {https://doi.org/10.3847/2515-5172/ad4cec},
year = {2024},
month = {may},
publisher = {The American Astronomical Society},
volume = {8},
number = {5},
pages = {137},
author = {Sanghi, Aniket and Liu, Michael C. and Dupuy, Trent J. and Best, William M. and Siverd, Robert J. and Zhang, Zhoujian},
title = {Ultracool Dwarf Absolute Magnitude Versus Spectral Type Relations for Euclid and Roman Near-infrared Filters},
journal = {Research Notes of the AAS}
}

@article{Euclid_prepXVIII,
	author = {{Euclid Collaboration} and {Schirmer, M.} and {Jahnke, K.} and {Seidel, G.} and {Aussel, H.} and {Bodendorf, C.} and {Grupp, F.} and {Hormuth, F.} and {Wachter, S.} and {Appleton, P. N.} and {Barbier, R.} and {Brinchmann, J.} and {Carrasco, J. M.} and {Castander, F. J.} and {Coupon, J.} and {De Paolis, F.} and {Franco, A.} and {Ganga, K.} and {Hudelot, P.} and {Jullo, E.} and {Lançon, A.} and {Nucita, A. A.} and {Paltani, S.} and {Smadja, G.} and {Strafella, F.} and {Venancio, L. M. G.} and {Weiler, M.} and {Amara, A.} and {Auphan, T.} and {Auricchio, N.} and {Balestra, A.} and {Bender, R.} and {Bonino, D.} and {Branchini, E.} and {Brescia, M.} and {Capobianco, V.} and {Carbone, C.} and {Carretero, J.} and {Casas, R.} and {Castellano, M.} and {Cavuoti, S.} and {Cimatti, A.} and {Cledassou, R.} and {Congedo, G.} and {Conselice, C. J.} and {Conversi, L.} and {Copin, Y.} and {Corcione, L.} and {Costille, A.} and {Courbin, F.} and {Da Silva, A.} and {Degaudenzi, H.} and {Douspis, M.} and {Dubath, F.} and {Dupac, X.} and {Dusini, S.} and {Ealet, A.} and {Farrens, S.} and {Ferriol, S.} and {Fosalba, P.} and {Frailis, M.} and {Franceschi, E.} and {Franzetti, P.} and {Fumana, M.} and {Garilli, B.} and {Gillard, W.} and {Gillis, B.} and {Giocoli, C.} and {Grazian, A.} and {Guzzo, L.} and {Haugan, S. V. H.} and {Hoekstra, H.} and {Holmes, W.} and {Hornstrup, A.} and {Kümmel, M.} and {Kermiche, S.} and {Kiessling, A.} and {Kilbinger, M.} and {Kitching, T.} and {Kohley, R.} and {Kunz, M.} and {Kurki-Suonio, H.} and {Laureijs, R.} and {Ligori, S.} and {Lilje, P. B.} and {Lloro, I.} and {Maciaszek, T.} and {Maiorano, E.} and {Mansutti, O.} and {Marggraf, O.} and {Markovic, K.} and {Marulli, F.} and {Massey, R.} and {Maurogordato, S.} and {Mellier, Y.} and {Meneghetti, M.} and {Merlin, E.} and {Meylan, G.} and {Moresco, M.} and {Moscardini, L.} and {Munari, E.} and {Nakajima, R.} and {Nichol, R. C.} and {Niemi, S. M.} and {Padilla, C.} and {Pasian, F.} and {Pedersen, K.} and {Percival, W. J.} and {Pettorino, V.} and {Pires, S.} and {Poncet, M.} and {Popa, L.} and {Pozzetti, L.} and {Prieto, E.} and {Raison, F.} and {Rhodes, J.} and {Rix, H.-W.} and {Roncarelli, M.} and {Rossetti, E.} and {Saglia, R.} and {Sartoris, B.} and {Scaramella, R.} and {Schneider, P.} and {Secroun, A.} and {Serrano, S.} and {Sirignano, C.} and {Sirri, G.} and {Stanco, L.} and {Tallada-Crespí, P.} and {Taylor, A. N.} and {Teplitz, H. I.} and {Tereno, I.} and {Toledo-Moreo, R.} and {Torradeflot, F.} and {Trifoglio, M.} and {Valentijn, E. A.} and {Valenziano, L.} and {Wang, Y.} and {Weller, J.} and {Zamorani, G.} and {Zoubian, J.} and {Andreon, S.} and {Bardelli, S.} and {Boucaud, A.} and {Camera, S.} and {Farinelli, R.} and {Graciá-Carpio, J.} and {Maino, D.} and {Medinaceli, E.} and {Mei, S.} and {Morisset, N.} and {Polenta, G.} and {Renzi, A.} and {Romelli, E.} and {Tenti, M.} and {Vassallo, T.} and {Zacchei, A.} and {Zucca, E.} and {Baccigalupi, C.} and {Balaguera-Antolínez, A.} and {Biviano, A.} and {Blanchard, A.} and {Borgani, S.} and {Bozzo, E.} and {Burigana, C.} and {Cabanac, R.} and {Cappi, A.} and {Carvalho, C. S.} and {Casas, S.} and {Castignani, G.} and {Colodro-Conde, C.} and {Cooray, A. R.} and {Courtois, H. M.} and {Crocce, M.} and {Cuby, J.-G.} and {Davini, S.} and {de la Torre, S.} and {Di Ferdinando, D.} and {Escartin, J. A.} and {Farina, M.} and {Ferreira, P. G.} and {Finelli, F.} and {Fotopoulou, S.} and {Galeotta, S.} and {Garcia-Bellido, J.} and {Gaztanaga, E.} and {George, K.} and {Gozaliasl, G.} and {Hook, I. M.} and {Ilić, S.} and {Kansal, V.} and {Kashlinsky, A.} and {Keihanen, E.} and {Kirkpatrick, C. C.} and {Lindholm, V.} and {Mainetti, G.} and {Maoli, R.} and {Martinelli, M.} and {Martinet, N.} and {Maturi, M.} and {Mauri, N.} and {McCracken, H. J.} and {Metcalf, R. B.} and {Monaco, P.} and {Morgante, G.} and {Nightingale, J.} and {Patrizii, L.} and {Peel, A.} and {Popa, V.} and {Porciani, C.} and {Potter, D.} and {Reimberg, P.} and {Riccio, G.} and {Sánchez, A. G.} and {Sapone, D.} and {Scottez, V.} and {Sefusatti, E.} and {Teyssier, R.} and {Tutusaus, I.} and {Valieri, C.} and {Valiviita, J.} and {Viel, M.} and {Hildebrandt, H.}},
	title = {Euclid preparation - XVIII. The NISP photometric system},
	DOI= "10.1051/0004-6361/202142897",
	url= "https://doi.org/10.1051/0004-6361/202142897",
	journal = {A\&A},
	year = 2022,
	volume = 662,
	pages = "A92",
}

@article{Dupuy&Liu_2012,
doi = {10.1088/0067-0049/201/2/19},
url = {https://doi.org/10.1088/0067-0049/201/2/19},
year = {2012},
month = {jun},
publisher = {The American Astronomical Society},
volume = {201},
number = {2},
pages = {19},
author = {Dupuy, Trent J. and Liu, Michael C.},
title = {THE HAWAII INFRARED PARALLAX PROGRAM. I. ULTRACOOL BINARIES AND THE L/T TRANSITION*,†},
journal = {The Astrophysical Journal Supplement Series}
}

@article{Burrows_1999,
doi = {10.1086/306811},
url = {https://doi.org/10.1086/306811},
year = {1999},
month = {feb},
publisher = {},
volume = {512},
number = {2},
pages = {843},
author = {Burrows, Adam and Sharp, C. M.},
title = {Chemical Equilibrium Abundances in Brown Dwarf and Extrasolar Giant Planet Atmospheres},
journal = {The Astrophysical Journal}
}

@article{Marley_2010,
doi = {10.1088/2041-8205/723/1/L117},
url = {https://doi.org/10.1088/2041-8205/723/1/L117},
year = {2010},
month = {oct},
publisher = {The American Astronomical Society},
volume = {723},
number = {1},
pages = {L117},
author = {Marley, Mark S. and Saumon, Didier and Goldblatt, Colin},
title = {A PATCHY CLOUD MODEL FOR THE L TO T DWARF TRANSITION},
journal = {The Astrophysical Journal Letters}
}

@article{Chabrier1996,
doi = {10.1086/309951},
url = {https://doi.org/10.1086/309951},
year = {1996},
month = {mar},
publisher = {},
volume = {459},
number = {2},
pages = {L91},
author = {Chabrier, Gilles and Baraffe, Isabelle and Plez, Bertrand},
title = {Mass-Luminosity Relationship and Lithium Depletion for Very Low Mass Stars},
journal = {The Astrophysical Journal}
}

@article{ATMO2020,
	author = {Phillips, M. W. and Tremblin, P. and Baraffe, I. and Chabrier, G. and Allard, N. F. and et al},
	title = {A new set of atmosphere and evolution models for cool T–Y brown dwarfs and giant exoplanets},
	DOI= "10.1051/0004-6361/201937381",
	url= "https://doi.org/10.1051/0004-6361/201937381",
	journal = {A\&A},
	year = 2020,
	volume = 637,
	pages = "A38",
}

@misc{morley_2024_12735103,
  author       = {Morley, Caroline V. and others},
  title        = {The Sonora Substellar Atmosphere Models: Diamondback},
  year         = {2024},
  publisher    = {Zenodo},
  doi          = {10.5281/zenodo.12735103}
}

@ARTICLE{Baraffe2015,
   author = {{Baraffe}, I. and {Homeier}, D. and {Allard}, F. and {Chabrier}, G.
	},
    title = "{New evolutionary models for pre-main sequence and main sequence low-mass stars down to the hydrogen-burning limit}",
  journal = {\aap},
archivePrefix = "arXiv",
   eprint = {1503.04107},
 primaryClass = "astro-ph.SR",
     year = 2015,
    month = may,
   volume = 577,
      eid = {A42},
    pages = {A42},
      doi = {10.1051/0004-6361/201425481},
   adsurl = {http://adsabs.harvard.edu/abs/2015A%26A...577A..42B}
}

@INPROCEEDINGS{Pyemir,
       author = {Pascual, S. and Cardiel, N. and Gallego, J. and Serrano, A.},
        title = "{PyEmir: Data Reduction Pipeline for EMIR, the GTC Near-IR Multi-Object Spectrograph}",
    booktitle = {Astronomical Data Analysis Software and Systems XIX},
         year = 2010,
       editor = {{Mizumoto}, Yoshihiko and {Morita}, KohIchiro and {Ohishi}, Masatoshi},
       series = {Astronomical Society of the Pacific Conference Series},
       volume = {434},
        month = dec,
        pages = {353},
       adsurl = {https://ui.adsabs.harvard.edu/abs/2010ASPC..434..353P}
}

@inproceedings{Tody1986,
author = {Doug Tody},
title = {{The Iraf Data Reduction And Analysis System}},
volume = {0627},
booktitle = {Instrumentation in Astronomy VI},
editor = {David L. Crawford},
organization = {International Society for Optics and Photonics},
publisher = {SPIE},
pages = {733 -- 748},
year = {1986},
doi = {10.1117/12.968154},
URL = {https://doi.org/10.1117/12.968154}
}

@article{Prochaska2020, doi = {10.21105/joss.02308}, url = {https://doi.org/10.21105/joss.02308}, year = {2020}, publisher = {The Open Journal}, volume = {5}, number = {56}, pages = {2308}, author = {Prochaska, J. Xavier and Hennawi, Joseph F. and Westfall, Kyle B. and Cooke, Ryan J. and Wang, Feige and Hsyu, Tiffany and Davies, Frederick B. and Farina, Emanuele Paolo and Pelliccia, Debora}, title = {PypeIt: The Python Spectroscopic Data Reduction Pipeline}, journal = {Journal of Open Source Software} }

@article{Kirkpatrick_1999,
doi = {10.1086/307414},
url = {https://doi.org/10.1086/307414},
year = {1999},
month = {jul},
publisher = {},
volume = {519},
number = {2},
pages = {802},
author = {Kirkpatrick, J. Davy and Reid, I. Neill and Liebert, James and Cutri, Roc M. and Nelson, Brant and Beichman, Charles A. and Dahn, Conard C. and Monet, David G. and Gizis, John E. and Skrutskie, Michael F.},
title = {Dwarfs Cooler than “M”: The Definition of Spectral Type “L” Using Discoveries from the 2-Micron All-Sky Survey (2MASS)*},
journal = {The Astrophysical Journal}
}

@article{Kirkpatrick_2010,
doi = {10.1088/0067-0049/190/1/100},
url = {https://doi.org/10.1088/0067-0049/190/1/100},
year = {2010},
month = {aug},
publisher = {The American Astronomical Society},
volume = {190},
number = {1},
pages = {100},
author = {Kirkpatrick, J. Davy and Looper, Dagny L. and Burgasser, Adam J. and Schurr, Steven D. and Cutri, Roc M. and Cushing, Michael C. and Cruz, Kelle L. and Sweet, Anne C. and Knapp, Gillian R. and Barman, Travis S. and Bochanski, John J. and Roellig, Thomas L. and McLean, Ian S. and McGovern, Mark R. and Rice, Emily L.},
title = {DISCOVERIES FROM A NEAR-INFRARED PROPER MOTION SURVEY USING MULTI-EPOCH TWO MICRON ALL-SKY SURVEY DATA*},
journal = {The Astrophysical Journal Supplement Series}
}

@article{Geballe_2002,
doi = {10.1086/324078},
url = {https://doi.org/10.1086/324078},
year = {2002},
month = {jan},
publisher = {},
volume = {564},
number = {1},
pages = {466},
author = {Geballe, T. R. and Knapp, G. R. and Leggett, S. K. and Fan, X. and Golimowski, D. A. and Anderson, S. and Brinkmann, J. and Csabai, I. and Gunn, J. E. and Hawley, S. L. and Hennessy, G. and Henry, T. J. and Hill, G. J. and Hindsley, R. B. and Ivezić, Ž. and Lupton, R. H. and McDaniel, A. and Munn, J. A. and Narayanan, V. K. and Peng, E. and Pier, J. R. and Rockosi, C. M. and Schneider, D. P. and Smith, J. Allyn and Strauss, M. A. and Tsvetanov, Z. I. and Uomoto, A. and York, D. G. and Zheng, W.},
title = {Toward Spectral Classification of L and T Dwarfs: Infrared and Optical Spectroscopy and Analysis},
journal = {The Astrophysical Journal}
}

@article{Martín_2018,
doi = {10.3847/1538-4357/aaaeb8},
url = {https://doi.org/10.3847/1538-4357/aaaeb8},
year = {2018},
month = {mar},
publisher = {The American Astronomical Society},
volume = {856},
number = {1},
pages = {40},
author = {Martín, Eduardo L. and Lodieu, Nicolas and Pavlenko, Yakiv and Béjar, Víctor J. S.},
title = {The Lithium Depletion Boundary and the Age of the Hyades Cluster∗},
journal = {The Astrophysical Journal}
}

@article{Cushing_2005,
doi = {10.1086/428040},
url = {https://doi.org/10.1086/428040},
year = {2005},
month = {apr},
publisher = {},
volume = {623},
number = {2},
pages = {1115},
author = {Cushing, Michael C. and Rayner, John T. and Vacca, William D.},
title = {An Infrared Spectroscopic Sequence of M, L, and T Dwarfs*},
journal = {The Astrophysical Journal}
}

@article{Martin_2022,
    author = {Martín, E L and Lodieu, N and del Burgo, C},
    title = {New constraints on the minimum mass for thermonuclear lithium burning in brown dwarfs},
    journal = {Monthly Notices of the Royal Astronomical Society},
    volume = {510},
    number = {2},
    pages = {2841-2850},
    year = {2022},
    month = {02},
    issn = {0035-8711},
    doi = {10.1093/mnras/stab2969},
    url = {https://doi.org/10.1093/mnras/stab2969},
    eprint = {https://academic.oup.com/mnras/article-pdf/510/2/2841/42098265/stab2969.pdf},
}

@article{Lodieu2015,
	author = {{Lodieu, N.} and {Burgasser, A. J.} and {Pavlenko, Y.} and {Rebolo, R.}},
	title = {A search for lithium in metal-poor L dwarfs⋆⋆⋆⋆⋆⋆},
	DOI= "10.1051/0004-6361/201425551",
	url= "https://doi.org/10.1051/0004-6361/201425551",
	journal = {A\&A},
	year = 2015,
	volume = 579,
	pages = "A58",
	month = "",
}

@article{Burgasser_2006,
doi = {10.1086/498563},
url = {https://doi.org/10.1086/498563},
year = {2006},
month = {feb},
publisher = {},
volume = {637},
number = {2},
pages = {1067},
author = {Burgasser, Adam J. and Geballe, T. R. and Leggett, S. K. and Kirkpatrick, J. Davy and Golimowski, David A.},
title = {A Unified Near-Infrared Spectral Classification Scheme for T Dwarfs},
journal = {The Astrophysical Journal}
}

@article{Scholz2010,
	author = {{Scholz, R.-D.}},
	title = {ULAS J141623.94+134836.3 – a faint common proper motion 
 companion of a nearby L dwarf - Serendipitous discovery of a cool brown dwarf in UKIDSS DR6},
	DOI= "10.1051/0004-6361/201014078",
	url= "https://doi.org/10.1051/0004-6361/201014078",
	journal = {A\&A},
	year = 2010,
	volume = 510,
	pages = "L8",
	month = "",
}

@article{Burningham2010,
    author = {Burningham, Ben and Leggett, S. K. and Lucas, P. W. and Pinfield, D. J. and Smart, R. L. and Day-Jones, A. C. and Jones, H. R. A. and Murray, D. and Nickson, E. and Tamura, M. and Zhang, Z. and Lodieu, N. and Tinney, C. G. and Osorio, M. R. Zapatero},
    title = {The discovery of a very cool binary system},
    journal = {Monthly Notices of the Royal Astronomical Society},
    volume = {404},
    number = {4},
    pages = {1952-1961},
    year = {2010},
    month = {06},
    issn = {0035-8711},
    doi = {10.1111/j.1365-2966.2010.16411.x},
    url = {https://doi.org/10.1111/j.1365-2966.2010.16411.x},
    eprint = {https://academic.oup.com/mnras/article-pdf/404/4/1952/3791671/mnras0404-1952.pdf},
}

@article{Faherty_2020,
doi = {10.3847/1538-4357/ab5303},
url = {https://doi.org/10.3847/1538-4357/ab5303},
year = {2020},
month = {feb},
publisher = {The American Astronomical Society},
volume = {889},
number = {2},
pages = {176},
author = {Faherty, Jacqueline K. and Goodman, Sam and Caselden, Dan and Colin, Guillaume and Kuchner, Marc J. and Meisner, Aaron M. and Gagné, Jonathan and Schneider, Adam C. and Gonzales, Eileen C. and Bardalez Gagliuffi, Daniella C. and Logsdon, Sarah E. and Allers, Katelyn and Burgasser, Adam J. and The Backyard Worlds: Planet 9 Collaboration},
title = {WISE 2150-7520AB: A Very Low-mass, Wide Comoving Brown Dwarf System Discovered through the Citizen Science Project Backyard Worlds: Planet 9*},
journal = {The Astrophysical Journal}
}

@article{Softich_2022,
doi = {10.3847/2041-8213/ac51d8},
url = {https://doi.org/10.3847/2041-8213/ac51d8},
year = {2022},
month = {feb},
publisher = {The American Astronomical Society},
volume = {926},
number = {2},
pages = {L12},
author = {Softich, Emma and Schneider, Adam C. and Patience, Jennifer and Burgasser, Adam J. and Shkolnik, Evgenya and Faherty, Jacqueline K. and Caselden, Dan and Meisner, Aaron M. and Kirkpatrick, J. Davy and Kuchner, Marc J. and Gagné, Jonathan and Gagliuffi, Daniella Bardalez and Cushing, Michael C. and Casewell, Sarah L. and Aganze, Christian and Hsu, Chih-Chun and Andersen, Nikolaj Stevnbak and Kiwy, Frank and Thévenot, Melina and The Backyard Worlds: Planet 9 Collaboration},
title = {CWISE J014611.20–050850.0AB: The Widest Known Brown Dwarf Binary in the Field},
journal = {The Astrophysical Journal Letters}
}

@article{Humphreys_2023,
doi = {10.3847/2515-5172/acf4a0},
url = {https://doi.org/10.3847/2515-5172/acf4a0},
year = {2023},
month = {aug},
publisher = {The American Astronomical Society},
volume = {7},
number = {8},
pages = {184},
author = {Humphreys, Austin and Meisner, Aaron M. and Burgasser, Adam J. and Hsu, Chih-Chun and Schneider, Adam C. and Theissen, Christopher A. and Aganze, Christian and Gerasimov, Roman and Schapera, Noah and Kirkpatrick, J. Davy and Marocco, Federico and Faherty, Jacqueline K. and Caselden, Dan and Kuchner, Marc J. and Cushing, Michael C. and The Backyard Worlds: Planet 9 Collaboration and The Backyard Worlds: Cool Neighbors Collaboration},
title = {Spectroscopic Confirmation of the Nearby, Wide-separation L Dwarf Pair CWISE J061741.79+194512.8AB},
journal = {Research Notes of the AAS}
}

@article{Kirkpatrick_2019,
doi = {10.3847/1538-4365/aaf6af},
url = {https://doi.org/10.3847/1538-4365/aaf6af},
year = {2019},
month = {jan},
publisher = {The American Astronomical Society},
volume = {240},
number = {2},
pages = {19},
author = {Kirkpatrick, J. Davy and Martin, Emily C. and Smart, Richard L. and Cayago, Alfred J. and Beichman, Charles A. and Marocco, Federico and Gelino, Christopher R. and Faherty, Jacqueline K. and Cushing, Michael C. and Schneider, Adam C. and Mace, Gregory N. and Tinney, Christopher G. and Wright, Edward L. and Lowrance, Patrick J. and Ingalls, James G. and Vrba, Frederick J. and Munn, Jeffrey A. and Dahm, Scott E. and McLean, Ian S.},
title = {Preliminary Trigonometric Parallaxes of 184 Late-T and Y Dwarfs and an Analysis of the Field Substellar Mass Function into the “Planetary” Mass Regime},
journal = {The Astrophysical Journal Supplement Series}
}

@article{Burgasser_2009,
doi = {10.1088/0004-6256/138/6/1563},
url = {https://doi.org/10.1088/0004-6256/138/6/1563},
year = {2009},
month = {oct},
publisher = {The American Astronomical Society},
volume = {138},
number = {6},
pages = {1563},
author = {Burgasser, Adam J. and Dhital, Saurav and West, Andrew A.},
title = {RESOLVED SPECTROSCOPY OF M DWARF/L DWARF BINARIES. III. THE “WIDE” L3.5/L4 DWARF BINARY 2MASS J15500845+1455180AB},
journal = {The Astronomical Journal}
}

@article{Artigau_2011,
doi = {10.1088/0004-637X/739/1/48},
url = {https://doi.org/10.1088/0004-637X/739/1/48},
year = {2011},
month = {sep},
publisher = {The American Astronomical Society},
volume = {739},
number = {1},
pages = {48},
author = {Artigau, E and Lafrenière, D and Doyon, R and Liu, M and Dupuy, T  and Albert, L and Gagné, J and Malo, L and Gratadour, D},
title = {DISCOVERY OF TWO L AND T BINARIES WITH WIDE SEPARATIONS AND PECULIAR PHOTOMETRIC PROPERTIES},
journal = {The Astrophysical Journal},
}

@article{Close_2007,
doi = {10.1086/513417},
url = {https://doi.org/10.1086/513417},
year = {2007},
month = {may},
publisher = {},
volume = {660},
number = {2},
pages = {1492},
author = {Close, Laird M. and Zuckerman, B. and Song, Inseok and Barman, Travis and Marois, Christian and Rice, Emily L. and Siegler, Nick and Macintosh, Bruce and Becklin, E. E. and Campbell, Randy and Lyke, James E. and Conrad, Al and Le Mignant, David},
title = {The Wide Brown Dwarf Binary Oph 1622–2405 and Discovery of a Wide, Low-Mass Binary in Ophiuchus (Oph 1623–2402): A New Class of Young Evaporating Wide Binaries?*},
journal = {The Astrophysical Journal}
}

@article{Close_2003,
doi = {10.1086/368177},
url = {https://doi.org/10.1086/368177},
year = {2003},
month = {apr},
publisher = {},
volume = {587},
number = {1},
pages = {407},
author = {Close, Laird M. and Siegler, Nick and Freed, Melanie and Biller, Beth},
title = {Detection of Nine M8.0-L0.5 Binaries: The Very Low Mass Binary Population and Its Implications for Brown Dwarf and Very Low Mass Star Formation},
journal = {The Astrophysical Journal}
}

@article{Burgasser_2003,
doi = {10.1086/346263},
url = {https://doi.org/10.1086/346263},
year = {2003},
month = {mar},
publisher = {},
volume = {586},
number = {1},
pages = {512},
author = {Burgasser, Adam J. and Kirkpatrick, J. Davy and Reid, I. Neill and Brown, Michael E. and Miskey, Cherie L. and Gizis, John E.},
title = {Binarity in Brown Dwarfs: T Dwarf Binaries Discovered with the Hubble Space Telescope Wide Field Planetary Camera 2},
journal = {The Astrophysical Journal}
}

@article{Zuckerman&Song2009,
	author = {{Zuckerman, B.} and {Song, I.}},
	title = {The minimum Jeans mass, brown dwarf companion IMF, and predictions for detection of Y-type dwarfs},
	DOI= "10.1051/0004-6361:200810038",
	url= "https://doi.org/10.1051/0004-6361:200810038",
	journal = {A\&A},
	year = 2009,
	volume = 493,
	number = 3,
	pages = "1149-1154",
}

@article{Low&Lynden-Bell1976,
    author = {Low, C. and Lynden-Bell, D.},
    title = {The Minimum Jeans Mass or When Fragmentation Must Stop},
    journal = {Monthly Notices of the Royal Astronomical Society},
    volume = {176},
    number = {2},
    pages = {367-390},
    year = {1976},
    month = {08},
    issn = {0035-8711},
    doi = {10.1093/mnras/176.2.367},
    url = {https://doi.org/10.1093/mnras/176.2.367},
    eprint = {https://academic.oup.com/mnras/article-pdf/176/2/367/2799126/mnras176-0367.pdf},
}

@misc{UltracoolSheet,
  author       = {Best, William M. J. and
                  Dupuy, Trent J. and
                  Liu, Michael C. and
                  Sanghi, Aniket and
                  Siverd, Robert J. and
                  Zhang, Zhoujian},
  title        = {The UltracoolSheet: Photometry, Astrometry, Spectroscopy, and Multiplicity for 4000+ Ultracool Dwarfs and Imaged Exoplanets},
  year         = {2025},
  publisher    = {Zenodo},
  doi          = {10.5281/zenodo.15802304}
}

@article{Bate2002,
    author = {Bate, Matthew R. and Bonnell, Ian A. and Bromm, Volker},
    title = {The formation mechanism of brown dwarfs},
    journal = {Monthly Notices of the Royal Astronomical Society},
    volume = {332},
    number = {3},
    pages = {L65-L68},
    year = {2002},
    month = {05},
    issn = {0035-8711},
    doi = {10.1046/j.1365-8711.2002.05539.x},
    url = {https://doi.org/10.1046/j.1365-8711.2002.05539.x},
    eprint = {https://academic.oup.com/mnras/article-pdf/332/3/L65/6406483/332-3-L65.pdf},
}

@article{Weinberg_Shapiro_Wasserman_1987,
  title={The evolution of wide binaries in the solar neighborhood},
  author={Weinberg, M. D. and Shapiro, S. L. and Wasserman, I.},
  journal={The Astrophysical Journal},
  volume={312},
  pages={367--389},
  year={1987},
  doi = {10.1086/164883},
  url ={https://ui.adsabs.harvard.edu/abs/1987ApJ...312..367W/abstract},
}

@article{burgasser2007,
  author  = {Burgasser, Adam J. and Reid, I. N. and Siegler, N. and others},
  title   = {Not Alone: Tracing the Origins of Very Low Mass Stars and Brown Dwarfs Through Multiplicity Studies},
  journal = {Protostars and Planets V},
  year    = {2007},
  pages   = {427},
  doi = {10.48550/arXiv.astro-ph/0602122},

}

@misc{Burgasser2014,
      title={The SpeX Prism Library: 1000+ Low-resolution, Near-infrared Spectra of Ultracool M, L, T and Y Dwarfs}, 
      author={Adam J. Burgasser},
      year={2014},
      eprint={1406.4887},
      archivePrefix={arXiv},
      primaryClass={astro-ph.SR},
      url={https://arxiv.org/abs/1406.4887}, 
}

@article{Burgasser_2006_2,
doi = {10.1086/506327},
url = {https://doi.org/10.1086/506327},
year = {2006},
month = {oct},
publisher = {},
volume = {166},
number = {2},
pages = {585},
author = {Burgasser, Adam J. and Kirkpatrick, J. Davy and Cruz, Kelle L. and Reid, I. Neill and Leggett, Sandy K. and Liebert, James and Burrows, Adam and Brown, Michael E.},
title = {Hubble Space Telescope NICMOS Observations of T Dwarfs: Brown Dwarf Multiplicity and New Probes of the L/T Transition},
journal = {The Astrophysical Journal Supplement Series}
}

@article{Fontanive2018,
    author = {Fontanive, Clémence and Biller, Beth and Bonavita, Mariangela and Allers, Katelyn},
    title = {Constraining the multiplicity statistics of the coolest brown dwarfs: binary fraction continues to decrease with spectral type},
    journal = {Monthly Notices of the Royal Astronomical Society},
    volume = {479},
    number = {2},
    pages = {2702-2727},
    year = {2018},
    month = {09},
    issn = {0035-8711},
    doi = {10.1093/mnras/sty1682},
    url = {https://doi.org/10.1093/mnras/sty1682},
    eprint = {https://academic.oup.com/mnras/article-pdf/479/2/2702/25147420/sty1682.pdf},
}

@article{Fontanive2023_10.1093/mnras/stad2870,
    author = {Fontanive, Clémence and Bedin, Luigi R and De Furio, Matthew and Biller, Beth and Anderson, Jay and Bonavita, Mariangela and Allers, Katelyn and Pantoja, Blake},
    title = {An HST survey of 33 T8 to Y1 brown dwarfs: NIR photometry and multiplicity of the coldest isolated objects},
    journal = {Monthly Notices of the Royal Astronomical Society},
    volume = {526},
    number = {2},
    pages = {1783-1798},
    year = {2023},
    month = {12},
    issn = {0035-8711},
    doi = {10.1093/mnras/stad2870},
    url = {https://doi.org/10.1093/mnras/stad2870},
    eprint = {https://academic.oup.com/mnras/article-pdf/526/2/1783/51800091/stad2870.pdf},
}

@article{McLean_2003,
doi = {10.1086/377636},
url = {https://doi.org/10.1086/377636},
year = {2003},
month = {oct},
publisher = {},
volume = {596},
number = {1},
pages = {561},
author = {McLean, Ian S. and McGovern, Mark R. and Burgasser, Adam J. and Kirkpatrick, J. Davy and Prato, L. and Kim, Sungsoo S.},
title = {The NIRSPEC Brown Dwarf Spectroscopic Survey. I. Low-Resolution Near-Infrared Spectra},
journal = {The Astrophysical Journal}
}

@article{Saumon_2012,
doi = {10.1088/0004-637X/750/1/74},
url = {https://doi.org/10.1088/0004-637X/750/1/74},
year = {2012},
month = {apr},
publisher = {The American Astronomical Society},
volume = {750},
number = {1},
pages = {74},
author = {Saumon, Didier and Marley, Mark S. and Abel, Martin and Frommhold, Lothar and Freedman, Richard S.},
title = {NEW H2 COLLISION-INDUCED ABSORPTION AND NH3 OPACITY AND THE SPECTRA OF THE COOLEST BROWN DWARFS},
journal = {The Astrophysical Journal}
}

@article{Burgasser_2002,
doi = {10.1086/324033},
url = {https://doi.org/10.1086/324033},
year = {2002},
month = {jan},
publisher = {},
volume = {564},
number = {1},
pages = {421},
author = {Burgasser, Adam J. and Kirkpatrick, J. Davy and Brown, Michael E. and Reid, I. Neill and Burrows, Adam and Liebert, James and Matthews, Keith and Gizis, John E. and Dahn, Conard C. and Monet, David G. and Cutri, Roc M. and Skrutskie, Michael F.},
title = {The Spectra of T Dwarfs. I. Near-Infrared Data and Spectral Classification},
journal = {The Astrophysical Journal}
}

@article{Gizis2003Hubble,
title={Hubble Space Telescope Observations of Binary Very Low Mass Stars and Brown Dwarfs},
author={J. Gizis and I. Reid and G. Knapp and J. Liebert and J. Kirkpatrick and D. Koerner and A. Burgasser},
journal={The Astronomical Journal},
year={2003},
volume={125},
pages={3302 - 3310},
doi={10.1086/374991}
}

@article{Allen_2007,
doi = {10.1086/521207},
url = {https://doi.org/10.1086/521207},
year = {2007},
month = {oct},
publisher = {},
volume = {668},
number = {1},
pages = {492},
author = {Allen, Peter R.},
title = {Star Formation via the Little Guy: A Bayesian Study of Ultracool Dwarf Imaging Surveys for Companions},
journal = {The Astrophysical Journal}
}

@article{rebolo1995,
  author    = {Rebolo, R. and Zapatero Osorio, M. R. and Mart{\'i}n, E. L.},
  title     = {Discovery of a brown dwarf in the Pleiades star cluster},
  journal   = {Nature},
  year      = {1995},
  volume    = {377},
  number    = {6545},
  pages     = {129--131},
  doi       = {10.1038/377129a0},
  url       = {https://doi.org/10.1038/377129a0}
}

@article{nakajima1995,
  author    = {Nakajima, T. and Oppenheimer, B. R. and Kulkarni, S. R. and Golimowski, D. A. and Matthews, K. and Durrance, S. T.},
  title     = {Discovery of a cool brown dwarf},
  journal   = {Nature},
  year      = {1995},
  volume    = {378},
  number    = {6556},
  pages     = {463--465},
  doi       = {10.1038/378463a0},
  url       = {https://doi.org/10.1038/378463a0}
}

@article{xuan2024,
  author   = {Xuan, Jerry W. and M{\'e}rand, Antoine and Thompson, William and Zhang, Yapeng and Sanghi, Aniket and Batygin, Konstantin and Knutson, Heather and Oppenheimer, Rebecca},
  title    = {The cool brown dwarf {Gliese} 229 {B} is a close binary},
  journal  = {Nature},
  year     = {2024},
  volume   = {634},
  number   = {8036},
  pages    = {1070--1074},
  doi      = {10.1038/s41586-024-08064-x},
  url      = {https://www.nature.com/articles/s41586-024-08064-x}
}

@article{Bate2009,
    author = {Bate, Matthew R.},
    title = {Stellar, brown dwarf and multiple star properties from hydrodynamical simulations of star cluster formation},
    journal = {Monthly Notices of the Royal Astronomical Society},
    volume = {392},
    number = {2},
    pages = {590-616},
    year = {2009},
    month = {01},
    issn = {0035-8711},
    doi = {10.1111/j.1365-2966.2008.14106.x},
    url = {https://doi.org/10.1111/j.1365-2966.2008.14106.x},
    eprint = {https://academic.oup.com/mnras/article-pdf/392/2/590/2985485/mnras0392-0590.pdf},
}

@article{Reipurth_2001,
doi = {10.1086/321121},
url = {https://doi.org/10.1086/321121},
year = {2001},
month = {jul},
publisher = {},
volume = {122},
number = {1},
pages = {432},
author = {Reipurth, Bo and Clarke, Cathie},
title = {The Formation of Brown Dwarfs as Ejected Stellar
Embryos},
journal = {The Astronomical Journal}
}

@article{Padoan_2004,
doi = {10.1086/345413},
url = {https://doi.org/10.1086/345413},
year = {2004},
month = {dec},
publisher = {},
volume = {617},
number = {1},
pages = {559},
author = {Padoan, Paolo and Nordlund, Ake},
title = {The “Mysterious” Origin of Brown Dwarfs},
journal = {The Astrophysical Journal}
}

@article{Goodwin2007,
	author = {{Goodwin, S. P.} and {Whitworth, A.}},
	title = {Brown dwarf formation by binary disruption},
	DOI= "10.1051/0004-6361:20066745",
	url= "https://doi.org/10.1051/0004-6361:20066745",
	journal = {A\&A},
	year = 2007,
	volume = 466,
	number = 3,
	pages = "943-948",
}

@article{Li_2015,
doi = {10.1088/0004-637X/805/2/116},
url = {https://doi.org/10.1088/0004-637X/805/2/116},
year = {2015},
month = {may},
publisher = {The American Astronomical Society},
volume = {805},
number = {2},
pages = {116},
author = {Li, Yun and Kouwenhoven, M. B. N. and Stamatellos, D. and Goodwin, S. P.},
title = {THE DYNAMICAL EVOLUTION OF LOW-MASS HYDROGEN-BURNING STARS, BROWN DWARFS, AND PLANETARY-MASS OBJECTS FORMED THROUGH DISK FRAGMENTATION},
journal = {The Astrophysical Journal}
}

@article{Luhman_2004,
doi = {10.1086/423666},
url = {https://doi.org/10.1086/423666},
year = {2004},
month = {oct},
publisher = {},
volume = {614},
number = {1},
pages = {398},
author = {Luhman, K. L.},
title = {The First Discovery of a Wide Binary Brown Dwarf*},
journal = {The Astrophysical Journal}
}

@article{Bejar_2008,
doi = {10.1086/527557},
url = {https://doi.org/10.1086/527557},
year = {2008},
month = {jan},
publisher = {},
volume = {673},
number = {2},
pages = {L185},
author = {Béjar, V. J. S. and Zapatero Osorio, M. R. and Pérez-Garrido, A. and Álvarez, C. and Martín, E. L. and Rebolo, R. and Villó-Pérez, I. and Díaz-Sánchez, A.},
title = {Discovery of a Wide Companion near the Deuterium-burning Mass Limit in the Upper Scorpius Association},
journal = {The Astrophysical Journal}
}

@article{Luhman_2009,
doi = {10.1088/0004-637X/691/2/1265},
url = {https://doi.org/10.1088/0004-637X/691/2/1265},
year = {2009},
month = {feb},
publisher = {The American Astronomical Society},
volume = {691},
number = {2},
pages = {1265},
author = {Luhman, K. L. and Mamajek, E. E. and Allen, P. R. and Muench, A. A. and Finkbeiner, D. P.},
title = {DISCOVERY OF A WIDE BINARY BROWN DWARF BORN IN ISOLATION*},
journal = {The Astrophysical Journal}
}

@article{Strampelli_2020,
doi = {10.3847/1538-4357/ab8eb3},
url = {https://doi.org/10.3847/1538-4357/ab8eb3},
year = {2020},
month = {jun},
publisher = {The American Astronomical Society},
volume = {896},
number = {1},
pages = {81},
author = {Strampelli, Giovanni M. and Aguilar, Jonathan and Pueyo, Laurent and Aparicio, Antonio and Gennaro, Mario and Ubeda, Leonardo and Robberto, Massimo},
title = {HST Survey of the Orion Nebula Cluster in the H2O 1.4 μm Absorption Band. III. The Population of Substellar Binary Companions},
journal = {The Astrophysical Journal}
}

@article{DeFurio_2022,
doi = {10.3847/1538-4357/ac36d4},
url = {https://doi.org/10.3847/1538-4357/ac36d4},
year = {2022},
month = {jan},
publisher = {The American Astronomical Society},
volume = {925},
number = {2},
pages = {112},
author = {De Furio, Matthew and Meyer, Michael R. and Reiter, Megan and Monnier, John and Kraus, Adam and Dupuy, Trent},
title = {Binary Formation in the Orion Nebula Cluster: Exploring the Substellar Limit},
journal = {The Astrophysical Journal}
}

@article{Mohandasan2026,
	author = {Mohandasan, A. and {Smart, R. L.} and {Reylé, C.} and {Le Brun, V.} and {Pérez-Garrido, A.} and {Bañados, E.} and {Jones, H. R. A.} and {Dupuy, T.} and {Goldman, B.} and {Casewell, S. L.} and {Zapatero Osorio, M. R.} and {Rejkuba, M.} and {Martín, E. L.} and {Muñoz Torres, S.} and {Domínguez-Tagle, C.} and {Žerjal, M.} and {Huélamo, N.} and {Lodieu, N.} and {Cruz, P.} and {Majidi, F. Z.} and {Rebolo, R.} and {Phillips, M. W.} and {Zhang, J.-Y.} and {Aghanim, N.} and {Altieri, B.} and {Amara, A.} and {Andreon, S.} and {Auricchio, N.} and {Baccigalupi, C.} and {Baldi, M.} and {Balestra, A.} and {Bardelli, S.} and {Battaglia, P.} and {Biviano, A.} and {Bonchi, A.} and {Branchini, E.} and {Brescia, M.} and {Brinchmann, J.} and {Camera, S.} and {Cañas-Herrera, G.} and {Capobianco, V.} and {Carbone, C.} and {Carretero, J.} and {Casas, S.} and {Castellano, M.} and {Castignani, G.} and {Cavuoti, S.} and {Chambers, K. C.} and {Cimatti, A.} and {Colodro-Conde, C.} and {Congedo, G.} and {Conselice, C. J.} and {Conversi, L.} and {Copin, Y.} and {Costille, A.} and {Courbin, F.} and {Courtois, H. M.} and {Cropper, M.} and {Da Silva, A.} and {Degaudenzi, H.} and {De Lucia, G.} and {Dole, H.} and {Douspis, M.} and {Dubath, F.} and {Dupac, X.} and {Dusini, S.} and {Escoffier, S.} and {Farina, M.} and {Faustini, F.} and {Ferriol, S.} and {Fotopoulou, S.} and {Frailis, M.} and {Franceschi, E.} and {Galeotta, S.} and {George, K.} and {Gillard, W.} and {Gillis, B.} and {Giocoli, C.} and {Gracia-Carpio, J.} and {Granett, B. R.} and {Grazian, A.} and {Grupp, F.} and {Haugan, S. V. H.} and {Hoar, J.} and {Holmes, W.} and {Hook, I. M.} and {Hormuth, F.} and {Hornstrup, A.} and {Jahnke, K.} and {Jhabvala, M.} and {Keihänen, E.} and {Kermiche, S.} and {Kiessling, A.} and {Kubik, B.} and {Kuijken, K.} and {Kümmel, M.} and {Kunz, M.} and {Kurki-Suonio, H.} and {Le Boulc’h, Q.} and {Le Brun, A. M. C.} and {Le Mignant, D.} and {Ligori, S.} and {Lilje, P. B.} and {Lindholm, V.} and {Lloro, I.} and {Mainetti, G.} and {Maino, D.} and {Maiorano, E.} and {Mansutti, O.} and {Marcin, S.} and {Marggraf, O.} and {Martinelli, M.} and {Martinet, N.} and {Marulli, F.} and {Massey, R.} and {Medinaceli, E.} and {Mei, S.} and {Mellier, Y.} and {Meneghetti, M.} and {Merlin, E.} and {Meylan, G.} and {Mora, A.} and {Moresco, M.} and {Moscardini, L.} and {Nakajima, R.} and {Neissner, C.} and {Niemi, S.-M.} and {Padilla, C.} and {Paltani, S.} and {Pasian, F.} and {Pedersen, K.} and {Percival, W. J.} and {Pettorino, V.} and {Pires, S.} and {Polenta, G.} and {Poncet, M.} and {Popa, L. A.} and {Pozzetti, L.} and {Raison, F.} and {Renzi, A.} and {Rhodes, J.} and {Riccio, G.} and {Romelli, E.} and {Roncarelli, M.} and {Saglia, R.} and {Sakr, Z.} and {Sapone, D.} and {Sartoris, B.} and {Schewtschenko, J. A.} and {Schirmer, M.} and {Schneider, P.} and {Schrabback, T.} and {Secroun, A.} and {Seidel, G.} and {Serrano, S.} and {Simon, P.} and {Sirignano, C.} and {Sirri, G.} and {Stanco, L.} and {Steinwagner, J.} and {Surace, C.} and {Tallada-Crespí, P.} and {Taylor, A. N.} and {Tereno, I.} and {Toledo-Moreo, R.} and {Torradeflot, F.} and {Tsyganov, A.} and {Tutusaus, I.} and {Valenziano, L.} and {Valiviita, J.} and {Vassallo, T.} and {Kleijn, G. Verdoes} and {Veropalumbo, A.} and {Vibert, D.} and {Wang, Y.} and {Weller, J.} and {Zacchei, A.} and {Zamorani, G.} and {Zerbi, F. M.} and {Zucca, E.} and {Martín-Fleitas, J.} and {Scottez, V.}},
	title = {Euclid: Quick Data Release (Q1) – Ultracool dwarfs in the Euclid Deep Fields★},
	DOI= "10.1051/0004-6361/202660157",
	url= "https://doi.org/10.1051/0004-6361/202660157",
	journal = {A\&A},
	year = 2026,
	volume = 713,
	pages = "A245", 
}
\bibliographystyle{aasjournalv7}

\end{document}